\documentclass{aa}

\usepackage[varg]{txfonts}
\usepackage[tbtags,fleqn]{amsmath}
\usepackage{amsfonts}
\usepackage{bbm}
\usepackage{graphicx}
\usepackage{natbib}
\usepackage[x11names]{xcolor}
\usepackage{url}

\newcommand{\PaperI}{Paper~I}

\newcommand{\dd}{\mathrm{d}}
\newcommand{\T}{\mathsf{T}}                       
\newcommand{\Prec}{\mathbf{\Theta}}               
\newcommand{\Normal}{\mathcal{N}}                 
\newcommand{\Like}{\mathcal{L}}                   
\newcommand{\Sel}{\mathcal{S}}                    
\newcommand{\Reg}{\mathcal{R}}                    
\newcommand{\Field}{\mathcal{F}}                  
\newcommand{\Ind}{\mathbbm{1}}                    
\newcommand{\epsSP}{\varepsilon_{\mathrm{SP}}}    
\newcommand{\ksheet}{\kappa_{\mathrm{s}}}         

\newcommand{\LP}{\Like^{\mathrm{P}}}              
\newcommand{\LG}{\Like^{\mathrm{G}}}              
\newcommand{\LS}{\Like^{\mathrm{S}}}              
\newcommand{\LJ}{\Like^{\mathrm{J}}}              
\newcommand{\LC}{\Like^{\mathrm{C}}}              

\begin{document}

\title{Hidden priors in strong-lensing likelihoods}
\subtitle{The source position, the mass sheet, and a contrast likelihood}
\author{Marco Lombardi}
\mail{marco.lombardi@unimi.it}
\institute{University of Milan, Department of Physics, via Celoria 16,
  I-20133 Milan, Italy}
\date{Received ***date***; Accepted ***date***}

\abstract
{Cluster lens models now fit hundreds of multiple images, and errors that
  act coherently on all image families no longer average out.}
{We identify such an error in the standard treatment of the unknown source
  positions of point-like images, and propose a likelihood that removes it.}
{We show that a broad prior on the source positions, independent of the
  lens, implies a hidden prior on the lens model. Interpreting source
  priors as selection models, we construct a contrast likelihood: the
  normalized density of the whitened relative image positions within each
  family, in the spirit of restricted maximum likelihood. We test it in toy
  models, on 140 mock clusters built on two different lens models (40 of
  them also fitted with the exact selection model), and on RXJ2248.}
{The hidden prior penalizes magnification and breaks the mass-sheet
  degeneracy; its bias, in posterior half-widths, grows as
  $(\sigma/\theta_\mathrm{E})\sqrt{K}$, with $\sigma$ the positional
  error, $\theta_\mathrm{E}$ the Einstein radius, and $K$ the number of
  families. In the mocks it shifts the main lens parameters, the mass
  profile, the magnifications, and the time delays by about 0.5 half-widths on
  average, with intervals shifted rather than inflated; in a galaxy-scale
  toy with an external mass sheet it biases $H_0$ by more than one half-width
  with six families. The contrast likelihood agrees with the exact
  selection model within about 0.2 half-widths, is calibrated in a linear model for any
  source population, and is invariant under the mass-sheet transformation; being a normalized
  probability, it also defines an evidence.}
{The contrast likelihood is an inexpensive replacement for the
  marginalization over the source positions, and corrects the default
  recommended in a previous paper \citep{Lombardi2024}.}


\maketitle
\nolinenumbers


\section{Introduction}
\label{sec:intro}

Strong lensing by galaxy clusters has entered a precision era. Deep imaging
with JWST and integral-field spectroscopy now provide catalogs of
hundreds of spectroscopically confirmed multiple images per cluster
\citep{Richard2021, Bergamini2023a, Bergamini2023b}, and multiply imaged supernovae turn cluster lenses into probes
of the Hubble constant: SN Refsdal \citep{Kelly2015, Kelly2023}, SN H0pe
\citep{Frye2024, Pascale2025}, and SN Encore and Requiem in MACS~J0138
\citep{Pierel2026, Bazzanini2026}. In these analyses the
uncertainty of the lens model, not of the time delays, dominates the error
budget \citep[e.g.,][]{Kelly2023, Pascale2025}. Its statistical part shrinks as the number
of images grows; its systematic part does not.

There are two kinds of systematic errors in a lens model. The first comes
from the physics that the model leaves out: substructure, line-of-sight
structures, the scatter of cluster members around their scaling relations.
We address it in a companion paper (Lombardi, in prep.). The second comes
from the inference itself: from choices that look technical, or
uninformative, and are made once and for all in a code. This paper is about
an error of the second kind. Such errors are dangerous because they are
\emph{coherent}: the same choice acts in the same direction on every family
of images, so its effect does not average out as the data grow, while the
statistical errors do. In units of the posterior half-width, a coherent bias grows
with the size of the data set.

The choice we examine is the treatment of the unknown source positions of
point-like images. Each family has a source position $\beta_k$, a nuisance
parameter that is either fitted or marginalized. The standard Bayesian
choice, which we also adopted in \citet[hereafter \PaperI]{Lombardi2024},
marginalizes it with a broad prior that does not depend on the lens model.
We show that this choice hides a prior on the lens model. The marginalization
adds to each family an Occam factor proportional to $|B_k|^{-1/2}$, where
$B_k$ is the source-plane precision of the family; this factor penalizes
magnification and breaks the mass-sheet degeneracy by a factor $(1 -
\ksheet)^2$ per family, with $\ksheet$ the convergence of the sheet. The
resulting bias, in units of the posterior half-width, grows as
$(\sigma/\theta_\mathrm{E})\sqrt{K}$, with $K$ the number of families,
$\sigma$ the positional error, and $\theta_\mathrm{E}$ the Einstein radius:
for clusters with $K \sim 100$ and independent errors $\sigma \simeq 0.5''$
it is of the order of one posterior half-width.

Similar effects have been noted in specific settings. \citet{Sonnenfeld2024}
showed that a fixed uniform prior on the source position biases the density
slope of galaxy-scale quads, and that normalizing it by the caustic area
removes the bias; \citet{Birrer2016} discussed the Occam factor of the
source size for extended sources; \citet{RuanKeeton2023} found biases on the
slope and on $H_0$ in mock quads with free source positions. Here we
generalize the argument to any prior on the source positions and to cluster
lenses, where the number of families makes the effect coherent and large.
We show that every source prior is a model of how the families were selected,
that the exact model is not available in practice, and that a simple
alternative, the \emph{contrast likelihood}, avoids the problem. The contrast
likelihood is the normalized density of the relative image positions within
each family. It needs no source prior and no tuning, it is invariant under
the mass-sheet transformation, and it treats free noise parameters correctly;
being normalized, it also defines an evidence. For fixed errors it shares its dependence on the lens
parameters with the profile likelihood, which is in common use without a
formal justification.

This paper is also a correction of \PaperI, where the marginalized form was
recommended precisely because it is a normalized likelihood with an
evidence. The requirement was right; the prior that satisfied it was not. We
quantify the bias on toy models, on 140 mock clusters with a known truth,
built on two lens models of different structure (40 of them also fitted with
the exact selection model), and on the cluster RXJ2248, and trace its
consequences on the mass profile, on magnifications, on time delays, and on
$H_0$.

The paper is organized as follows. Section~\ref{sec:likelihood} recalls the
likelihood of point images and the treatments of the source position.
Section~\ref{sec:hidden} derives the hidden prior and its scaling, and
Sect.~\ref{sec:selection} interprets source priors as selection models.
Section~\ref{sec:contrast} introduces the contrast likelihood, with
practical recipes for each analysis scheme in
Sect.~\ref{sec:contrast_recipes}; it is tested on toy models in Sect.~\ref{sec:toys} and on mock clusters in
Sect.~\ref{sec:mocks}. Section~\ref{sec:derived} discusses derived quantities
and $H_0$, Sect.~\ref{sec:epssp} a diagnostic for the source-plane
approximation, and Sect.~\ref{sec:realdata} the cluster RXJ2248. Section~\ref{sec:recommendations} gives our recommendations
and conclusions.
\label{sec:intro}}

\section{Point-image likelihoods}
\label{sec:likelihood}

We recall the likelihood of multiple images of point-like sources and the
treatment of the source positions in \PaperI, whose notation we follow with
an explicit labeling of the families. The main symbols are listed in
Appendix~\ref{app:notation}.

\subsection{The linearized family}
\label{sec:families}
\label{sec:linearized}

Source $k \in \{1, \dots, K\}$, at redshift $z_k$ and position $\beta_k$,
produces $P_k \ge 2$ predicted images $\theta_{ki}$, of which $I_k$ are
observed at $\hat\theta_{ki}$. We assume a correct association of observed
and predicted images and independent Gaussian errors,
\begin{align}
  \hat\theta_{ki} & {} = \theta_{ki} + \epsilon_{ki} ,
  &
  \epsilon_{ki} & {} \sim \Normal\bigl(0, \Prec_{ki}^{-1}\bigr) ,
  \label{eq:generative}
\end{align}
with $\Prec_{ki}$ the precision matrix of image $i$. We call $D_k$ the data
of family $k$, and $\hat\theta_k$ the $2I_k$-vector stacking its images, with
block-diagonal precision $\Prec_k$. We denote by $\lambda$ the lens
parameters ($L$ in \PaperI), including the cosmological ones when free. The
lens mapping to the plane of source $k$ is $\beta = f_k(\theta) \equiv
f(\theta; \lambda, z_k)$, with Jacobian $A_k(\theta)$ and magnification $\mu
= 1/\det A_k$. A hat denotes quantities at the observed images:
$\hat\beta_{ki} = f_k(\hat\theta_{ki})$ and $\hat A_{ki} =
A_k(\hat\theta_{ki})$, while $A_{ki}$ is the Jacobian at the predicted image.

The likelihood of family $k$ is the image-plane density
\begin{equation}
  P(D_k \mid \lambda, \beta_k)
  = \prod_{i=1}^{I_k} \left| \frac{\Prec_{ki}}{2\pi} \right|^{1/2}
    \mathrm{e}^{-\frac{1}{2} (\hat\theta_{ki} - \theta_{ki})^\T \Prec_{ki}
    (\hat\theta_{ki} - \theta_{ki})} ,
  \label{eq:L_IP}
\end{equation}
where $\theta_{ki}(\lambda, \beta_k)$ solves $f_k(\theta_{ki}) = \beta_k$.
Linearizing the mapping at the observed images, $\hat\theta_{ki} -
\theta_{ki} \simeq \hat A_{ki}^{-1} (\hat\beta_{ki} - \beta_k)$
(Eq.~I.44),\footnote{Equation numbers prefixed by ``I'' refer to \PaperI.}
the image precisions map into the source-plane precisions (Eqs.~I.48--I.49)
\begin{align}
  B_{ki} & {} = \hat A_{ki}^{-\T} \Prec_{ki} \hat A_{ki}^{-1} ,
  &
  B_k & {} = \sum_{i} B_{ki} ,
  &
  \bar\beta_k & {} = B_k^{-1} \sum_{i} B_{ki} \hat\beta_{ki} ,
  \label{eq:Bk}
\end{align}
and Eq.~\eqref{eq:L_IP} becomes the source-plane likelihood of \PaperI\
(Eq.~I.46),
\begin{equation}
  P(D_k \mid \lambda, \beta_k) \simeq C_k \,
  \mathrm{e}^{-\chi^2_k/2} \,
  \mathrm{e}^{-\frac{1}{2} (\beta_k - \bar\beta_k)^\T B_k (\beta_k -
  \bar\beta_k)} ,
  \label{eq:L_SP}
\end{equation}
with $C_k = \prod_i |\Prec_{ki} / 2\pi|^{1/2}$ and $\chi^2_k = \sum_i
(\hat\beta_{ki} - \bar\beta_k)^\T B_{ki} (\hat\beta_{ki} - \bar\beta_k)$.
Here $\chi^2_k$, $B_k$, and $\bar\beta_k$ depend on $\lambda$, while $C_k$
does not unless the errors are free parameters.

\subsection{Profile and marginal likelihoods}
\label{sec:treatments}

We write $\Like_k(\lambda)$ for the likelihood of family $k$ once $\beta_k$
has been removed, with a superscript for the method. Setting $\beta_k =
\bar\beta_k$ gives the \emph{profile likelihood}
\begin{equation}
  \LP_k(\lambda) = \max_{\beta_k} P(D_k \mid \lambda, \beta_k) \simeq C_k \,
  \mathrm{e}^{-\chi^2_k(\lambda)/2} .
  \label{eq:LP}
\end{equation}
It is not a probability density of the data. The point $\bar\beta_k$ at
which it is evaluated is estimated from the same images, so the data enter
twice: as the observations, and through the choice of the source. A shift of
all the images that corresponds to a shift of the source leaves $\LP_k$
unchanged, so its integral over the data diverges and it defines no
evidence. For the same reason, the predicted images follow the noise: the
fitted source absorbs two of the $2I_k$ noise components of each family, and
$\chi^2_k$ has $2I_k - 2$ degrees of freedom instead of $2I_k$. With fixed
errors this is harmless. With free errors, the profile likelihood attributes
the smaller scatter to all $2I_k$ components, and underestimates the error
variance by the factor $(I_k - 1)/I_k$, one half for doubles; the bias does
not decrease with $K$, since each new family brings two new parameters
\citep{NeymanScott1948}.

\PaperI\ instead marginalizes $\beta_k$ with its conjugate prior $P(\beta_k)
= \Normal(\beta_k; \hat\beta_{k0}, B_{k0}^{-1})$ (Eq.~I.50). The result is
the evidence over the source position (Eqs.~I.54--I.55), which we write as
\begin{equation}
  \LG_k(\lambda) = \LP_k(\lambda) \, \frac{2\pi}{|B_k|^{1/2}} \,
    \Normal\bigl(\bar\beta_k; \hat\beta_{k0}, B_k^{-1} + B_{k0}^{-1}\bigr) .
  \label{eq:LG}
\end{equation}
For a very broad prior the last factor is essentially constant over any
realistic posterior; for $B_{k0} \to 0$, Eq.~\eqref{eq:LG} reduces to the
flat-prior evidence of Eqs.~I.56--I.58. Unlike $\LP_k$, $\LG_k$ is a genuine
density of the data and defines an evidence, which is why \PaperI\ recommended
it. It differs from $\LP_k$ by the factor $2\pi |B_k|^{-1/2}$, which depends
on $\lambda$ through the Jacobians. Section~\ref{sec:hidden} shows that this
factor biases the inference. The direction of \PaperI\ was nevertheless right:
what must change is the prior on $\beta_k$, not the requirement of a
normalized likelihood. The contrast likelihood of Sect.~\ref{sec:contrast}
satisfies this requirement without a source prior.

\subsection{Modeling schemes}
\label{sec:schemes}

We consider the three analyses of point images of \PaperI\ (its
Table~1). In the \emph{source-plane} analysis,
Eqs.~\eqref{eq:LP}--\eqref{eq:LG} are used as written. In the \emph{fast
image-plane} analysis, $C_k \mathrm{e}^{-\chi^2_k/2}$ is replaced by the
exact $P(D_k \mid \lambda, \bar\beta_k)$, with the images found by solving
the lens equation for the source at $\bar\beta_k$. In the
\emph{image-plane} analysis, $\beta_k$ is a free parameter with a prior
independent of $\lambda$, and the sampler performs the marginalization
numerically.
All schemes therefore inherit the factor $2\pi |B_k|^{-1/2}$: the effect
discussed here belongs to the prior, not to the scheme. The schemes can be
mixed family by family; Sect.~\ref{sec:epssp} discusses when the
linearization fails.


\section{The hidden prior}
\label{sec:hidden}

\subsection{The Occam factor of the source position}
\label{sec:occam}

For any prior $P(\beta_k \mid \lambda)$ that varies slowly on the scale
$B_k^{-1/2}$, Laplace's method applied to Eq.~\eqref{eq:L_SP} gives
\begin{equation}
  \Like_k(\lambda) = \int P(D_k \mid \lambda, \beta_k) \, P(\beta_k \mid
  \lambda) \, \dd^2\beta_k
  \simeq \LP_k \, \frac{2\pi P(\bar\beta_k \mid \lambda)}{|B_k|^{1/2}} .
  \label{eq:laplace}
\end{equation}
The factor $2\pi |B_k|^{-1/2}$ is the area of the source positions allowed
by the data and, for a flat prior, $P(\bar\beta_k \mid \lambda)$ is the
inverse of the area allowed by the prior: their product is the Occam factor
of the source \citep{MacKay}. With the default prior the last factor is
constant, and all the $\lambda$ dependence of $\LG_k / \LP_k$ is in
$|B_k|^{-1/2}$. For a single image with isotropic errors $\sigma$,
$|B_{ki}|^{1/2} = |\hat\mu_{ki}| / \sigma^2$, with $\hat\mu_{ki}$ the
magnification at the observed image, so the factor is $2\pi\sigma^2 /
|\hat\mu_{ki}|$: a magnified image maps its error circle onto a smaller
source region, and the marginalization rewards models that leave more room
to the source.

Since the factor does not involve the source, the default posterior is the
profile likelihood times a prior on the lens model,
\begin{equation}
  P(\lambda \mid D) \propto P(\lambda) \prod_k \LG_k(\lambda)
  \propto \underbrace{P(\lambda) \prod_k |B_k(\lambda)|^{-1/2}}_{\text{hidden
  prior}} \; \prod_k \LP_k(\lambda) .
  \label{eq:hidden_prior}
\end{equation}
The Jacobians are evaluated at the observed images, but near the true model
$\hat A_{ki} \simeq A_{ki}$ to within the errors, and the term is a fixed
function of $\lambda$. It is never stated explicitly, and it
multiplies whatever prior the modeler has chosen. We call it the hidden prior.

\subsection{The mass-sheet transformation}
\label{sec:mst}

\begin{figure*}
  \centering
  \includegraphics[width=\hsize]{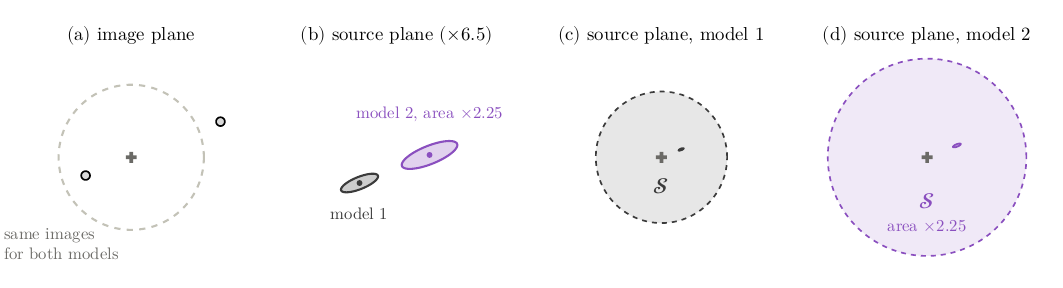}
  \caption{Occam factor of the source position for a singular isothermal
  sphere with $\theta_\mathrm{E} = 1$ and two images of one source; the cross
  marks the lens center. (a)
  Image plane: the Einstein ring (dashed), the images and their error
  circles (enlarged for visibility), identical for the original model (model~1) and for its
  mass-sheet transform with $\ksheet = -0.5$ (model~2). (b) Source plane,
  magnified 6.5 times: model~1 maps the error circles onto the gray ellipse,
  model~2 onto the purple one, $(1 - \ksheet)^2 = 2.25$ times larger in area;
  with a flat prior, model~2 is 2.25 times more likely. (c, d) The whole
  source plane: the selected region $\Sel_k$ (shaded disk: sources with two
  images) grows by the same factor, so the ratio of the two areas, which enters the
  selection-conditioned likelihood~\eqref{eq:LS}, is unchanged.}
  \label{fig:mst_toy}
  \label{fig:selection_toy}
\end{figure*}

A mass sheet of convergence $\ksheet$ changes the deflection $\alpha$ into
$(1 - \ksheet) \alpha + \ksheet \theta$, so that, for a single source plane,
$f_k \to (1 - \ksheet) f_k$ \citep{FalcoGorensteinShapiro1985,
SchneiderSluse2013}.\footnote{$1 - \ksheet$ is the parameter $\lambda$ of
\citet{SchneiderSluse2013}, a symbol we reserve for the lens parameters.}
The images do not move, $\chi^2_k$ is invariant, and so is $\LP_k$; but
$B_k$ scales as $(1 - \ksheet)^{-2}$, and the default likelihood of $K$
families at one redshift is multiplied by $(1 - \ksheet)^{2K}$. It favors
$\ksheet < 0$, that is, smaller magnifications, $\mu \to \mu / (1 -
\ksheet)^2$. Figure~\ref{fig:mst_toy}(a, b) illustrates this for one
family: two models predict the same images with the same $\chi^2$, but the
second maps the error circles onto a source-plane ellipse $2.25$ times
larger, and is preferred by the same factor.

The source position is not an observable \citep{Kochanek2006}: its scale is
set by the lens model, and a prior on $\beta_k$ independent of $\lambda$ is
flat in a coordinate that is not orthogonal to $\lambda$
\citep{CoxReid1987}. With several source redshifts, or other constraints on
the mass profile, the degeneracy is broken, and the hidden prior tilts the
posterior along the directions that remain weakly constrained: the slope and
core radius of the profile and, through the distance ratios, the cosmological
parameters.

\subsection{A coherent bias}
\label{sec:scaling}

The hidden prior acts in the same direction for every family, and its
strength does not depend on the quality of the data. Write the default
log-posterior as $\ell_D + \ell_O$, with $\ell_D = -\frac{1}{2} \sum_k
\chi^2_k$ and $\ell_O = -\frac{1}{2} \sum_k \log|B_k|$. Near the maximum
$\hat\lambda$ of $\ell_D$, $\ell_D \simeq \mathrm{const} - \frac{1}{2}
(\lambda - \hat\lambda)^\T F (\lambda - \hat\lambda)$ and $\ell_O \simeq
\mathrm{const} + g^\T (\lambda - \hat\lambda)$, with $F$ the Fisher matrix of
the data and $g = \nabla\ell_O(\hat\lambda)$. The posterior moves by $\Delta\lambda
= F^{-1} g$, while its covariance stays $F^{-1}$ to leading order. The
largest shift of a linear combination of the parameters, in units of its
posterior standard deviation, is
\begin{equation}
  b_{\max} = \bigl( g^\T F^{-1} g \bigr)^{1/2}
  \sim \frac{\sigma}{\theta_\mathrm{E}} \sqrt{K} .
  \label{eq:scaling}
\end{equation}
The scaling follows because, for isotropic errors, $\log|B_k| = -4\log\sigma +
\log \bigl|\sum_i \hat A_{ki}^{-\T} \hat A_{ki}^{-1}\bigr|$: each family
contributes to $g$ a push independent of $\sigma$. We assume that these pushes
have the same sign, since every family favors smaller magnifications, along
the direction of the mass sheet (the toys and mocks of Sects.~\ref{sec:toys}
and \ref{sec:mocks} confirm it), so that $g \propto K$; while $F \sim K
\theta_\mathrm{E}^2 / \sigma^2$ for parameters measured in relative units,
with $\theta_\mathrm{E}$ setting the scale of the lens. The prior applies the
same force to every family, and the data resist with a stiffness $\propto K /
\sigma^2$: the shift grows as $\sigma^2$, the width as $\sigma / \sqrt{K}$. If
the pushes had random signs, $g$ would grow as $\sqrt{K}$ and $b_{\max}$ would
not grow with $K$. Clusters observed with JWST, with $K \sim 100$ families and
errors $\sigma \simeq 0.5''$, are close to the worst case. When these errors
are dominated by unmodeled deflections, correlated across the field, the
assumption of independent errors behind $F \propto K / \sigma^2$ fails, and
the scaling is only indicative.

Adding parameters does not help: by block inversion of $F$, $g^\T F^{-1} g$
cannot decrease when parameters are added. And since the width is
unchanged, the intervals are displaced, not inflated, and look normal.
Equation~\eqref{eq:scaling} is verified in the toys (Sect.~\ref{sec:toys}),
with biases up to 15 half-widths, and in the mock clusters
(Sect.~\ref{sec:mocks}).
\label{sec:hidden}}

\section{Source priors as selection models}
\label{sec:selection}

The families of a lens model are not random sources: they were selected
because they are multiply imaged and because enough of their images were
detected. Every prior on $\beta_k$ is therefore a model of this selection.

\subsection{The selection-conditioned prior}
\label{sec:selection_prior}

Let $\Field$ be the field where images can be detected, minus the masks
around bright galaxies, and $\Sel_k(\lambda)$ the region of the plane of
source $k$ whose sources have at least two images in $\Field$, with area
$|\Sel_k|$. For sources uniform on the sky, the prior conditioned on the
selection is $\Ind_{\Sel_k}(\beta_k) / |\Sel_k(\lambda)|$, with $\Ind$ the
indicator function, and Eq.~\eqref{eq:laplace} gives
\begin{equation}
  \LS_k(\lambda) \simeq \LP_k(\lambda) \, \frac{2\pi |B_k|^{-1/2}}
  {|\Sel_k(\lambda)|} \, p_{\Sel,k}(\lambda) ,
  \label{eq:LS}
\end{equation}
where $p_{\Sel,k}$, the posterior probability that the source lies in
$\Sel_k$, is close to unity unless $\bar\beta_k$ is near the boundary. The
Occam factor has become a ratio of two areas, both scaling as $(1 -
\ksheet)^2$ under a mass sheet (Fig.~\ref{fig:mst_toy}c, d): the degeneracy
is restored, and only the data can break it. The default differs from this
exact model only by the factor $p_{\Sel,k} / |\Sel_k|$, that is, it assumes a
selected area independent of $\lambda$; the profile likelihood is exact
whenever the ratio of the two areas is independent of $\lambda$. For galaxy-scale quads,
\citet{Sonnenfeld2024} showed that a fixed uniform source prior biases the
density slope, and that normalizing by the caustic area removes the bias;
Eq.~\eqref{eq:LS} applies the same correction to every family of a cluster,
at its own redshift.

\subsection{Jeffreys prior and magnification bias}
\label{sec:jeffreys}
\label{sec:magbias}

A different prior follows from the information that the images carry on the
source. With $B_k(\beta; \lambda)$ the precision~\eqref{eq:Bk} of the model
images of a source at $\beta$, computed with a nominal precision
$\tilde\Prec$, the Jeffreys prior restricted to $\Sel_k$ is $|B_k(\beta;
\lambda)|^{1/2} \Ind_{\Sel_k} / Z_k(\lambda)$, and Eq.~\eqref{eq:laplace}
gives
\begin{align}
  \LJ_k(\lambda) & {} \simeq \LP_k(\lambda) \, \frac{2\pi}{Z_k(\lambda)} \,
  p_{\Sel,k}(\lambda) ,
  &
  Z_k & {} = \int_{\Sel_k} |B_k(\beta; \lambda)|^{1/2} \, \dd^2\beta .
  \label{eq:LJ}
\end{align}
The Occam factor cancels against the prior, leaving a normalization that
depends only on how the lens maps $\Sel_k$. Since $|B_k|^{1/2} \dd^2\beta$
is an image-plane measure (for one image, $|\mu| \dd^2\beta = \dd^2\theta$),
$Z_k$ is mass-sheet invariant, and approximately proportional to the area
$|\Reg_k(\lambda)|$ of the image-plane region covered by the images of the
selected sources (Appendix~\ref{app:jeffreys}). The Jeffreys prior describes
images uniformly distributed in the image plane.

Flux limits add a magnification bias. For sources with counts $N(>F) \propto
F^{-a}$, the selection prior becomes $\Ind_{\Sel_k}
|\mu_\mathrm{obs}|^a / N_{a,k}(\lambda)$, where $\mu_\mathrm{obs}$ is the
magnification of the image that limits the detection (the second-brightest
observable one) and $N_{a,k}$ the normalization. The density of detected
images scales as $|\mu|^{a-1}$, so $a = 0$ is Eq.~\eqref{eq:LS} and $a = 1$
gives a uniform density of images, as the Jeffreys prior. Depending on how
the families are found, $a$ ranges from 0 (selection by surface brightness)
to about 1 (unresolved sources selected by flux), and can differ among
families (Appendix~\ref{app:jeffreys}).

\subsection{Why the exact prior is not available}
\label{sec:not_available}

These likelihoods cannot be used for a real cluster. The region
$\Sel_k(\lambda)$ requires the caustics at the redshift of each family, at
every likelihood evaluation, together with the field, the masks and the
multiplicity criterion; on a grid this costs 10--12 times the likelihood
for a single lens plane (Appendix~\ref{app:selection_area}). The selection
itself is uncertain: families are found through different channels, with
detection limits that vary across the field. Even the multiplicity criterion
is delicate: in RXJ2248 (Sect.~\ref{sec:realdata}) five of 21 families have a
model image within $0.7''$ of a cluster member, so a criterion requiring all
images to be observable contradicts the data. The magnification-weighted
normalizations need a fine resolution near the critical curves of the
members; on RXJ2248, the exact $Z_k$ is dominated by hidden images near
members, and a reweighting to it keeps only 3--6\% of the samples. We
therefore use the exact selection model as a reference only where it is
known by construction, in toys and mocks, and, under explicit assumptions on
the selection, as a check on RXJ2248. For real data we need a likelihood
that does not require the selection.
\label{sec:selection}}

\section{The contrast likelihood}
\label{sec:contrast}

The selection acts on the source position, not on how the images scatter
around the positions predicted for a given source. A likelihood built from
the part of the data whose distribution is the same for every $\beta_k$ is
therefore insensitive to the selection and to any prior on $\beta_k$. In the
linearized family these data are the positions of the images relative to
each other, once the best-fitting source has been removed: the contrasts of
the family.

\subsection{Construction}
\label{sec:contrast_construction}

In the linearized family, the stacked predicted images are an affine
function of the source, $\theta_k = t_k(\lambda) + X_k(\lambda) \beta_k$,
with $X_k$ the $2I_k \times 2$ matrix stacking the $\hat A_{ki}^{-1}$. The
whitened residuals $y_k = \Prec_k^{1/2} (\hat\theta_k - t_k) = W_k \beta_k +
\epsilon'_k$, with $W_k = \Prec_k^{1/2} X_k$, have standard normal errors,
and $W_k^\T W_k = B_k$. Let $Q_k$ be a $2I_k \times (2I_k - 2)$ matrix with
orthonormal columns orthogonal to $W_k$. The whitened contrasts $u_k =
Q_k^\T y_k \sim \Normal(0, I_{2I_k - 2})$ have the same distribution for
every $\beta_k$, and $|u_k|^2 = \chi^2_k$. Their density is the
\emph{contrast likelihood}
\begin{equation}
  \LC_k(\lambda) = (2\pi)^{-(I_k - 1)} \, \mathrm{e}^{-\chi^2_k(\lambda)/2}
  = \frac{2\pi}{|\Prec_k|^{1/2}} \, \LP_k(\lambda) .
  \label{eq:LC}
\end{equation}

For fixed errors, of any structure, $\LC_k$ has the same dependence on
$\lambda$ as the profile likelihood, but it is a different object. $\LP_k$ is
the data density at a point chosen with the data; $\LC_k$ is a normalized
density of $2I_k - 2$ observable quantities. Since their distribution does
not depend on $\beta_k$, $P(\lambda) \prod_k \LC_k$ acts as a posterior of
$\lambda$ given the contrasts, whatever the source population and the
selection. Since $Q_k$ and $t_k$ depend on $\lambda$, the contrasts are not a
fixed statistic, and the precise statement is the factorization of
Sect.~\ref{sec:contrast_prior}: $\LC_k$ is the exact likelihood when the
prior density of $B_k^{1/2}\beta_k$ does not depend on $\lambda$, and
otherwise it discards the information of the source component. It uses less
information than the full data, but in the linear model of
Sect.~\ref{sec:toys} its credible intervals have nominal coverage, on
average over the prior, for every source distribution we tested. It also
defines an evidence (Sect.~\ref{sec:contrast_evidence}) and handles free
errors correctly (Sect.~\ref{sec:contrast_noise}), where the profile
likelihood fails.

This is the restricted, or residual, likelihood (REML) of variance-component
models \citep{PattersonThompson1971, Harville1974}, with the source positions
in the role of the fixed effects. In REML, however, the design matrix is
known, whereas here $X_k$ depends on $\lambda$, and the choice of contrasts
matters. The standard normalization of \citet{Harville1974}, built on
unwhitened contrasts, gives $\LP_k \, 2\pi (|X_k^\T X_k| / |B_k|)^{1/2}$,
which agrees with Eq.~\eqref{eq:LC} only for equal isotropic errors within
each family, and is biased otherwise (Sect.~\ref{sec:toys}).

\subsection{Free noise parameters}
\label{sec:contrast_noise}

Let the covariance of the images depend on parameters $s$, $\Sigma_k(s)$, and
whiten with a fixed reference precision $\Prec_{\mathrm{ref},k}$, such as the
catalog errors. The contrasts are then Gaussian with covariance $Q_k^\T
\Prec_{\mathrm{ref},k}^{1/2} \Sigma_k \Prec_{\mathrm{ref},k}^{1/2} Q_k$, and
their density reduces exactly to (Appendix~\ref{app:derivations})
\begin{equation}
  \LC_k(\lambda, s) = \frac{2\pi}{|\Prec_{\mathrm{ref},k}|^{1/2}}
  \left[ \frac{|B_{\mathrm{ref},k}|}{|B_k(\lambda, s)|} \right]^{1/2}
  \LP_k(\lambda, s) ,
  \label{eq:LC_noise}
\end{equation}
where $\LP_k(\lambda, s)$ is the profile likelihood with covariance
$\Sigma_k(s)$, and $B_k(\lambda, s)$ and $B_{\mathrm{ref},k}$ are the
precisions~\eqref{eq:Bk} computed with $\Sigma_k^{-1}$ and with
$\Prec_{\mathrm{ref},k}$. For a common scale, $\Sigma_k = s^2
\Prec_{\mathrm{ref},k}^{-1}$, this is $(2\pi s^2)^{-(I_k-1)}
\exp(-\chi^2_{\mathrm{ref},k} / 2s^2)$: each family contributes $2I_k - 2$
degrees of freedom. The profile likelihood counts $2I_k$, and its estimate
of $s^2$ is biased low by $\sum_k (I_k - 1) / \sum_k I_k$, a factor 2 for
doubles \citep{NeymanScott1948}; in toy A of Sect.~\ref{sec:toys}, with
$K = 1000$ doubles, it gives $\hat s^2 / s^2 = 0.501 \pm 0.001$, against
$1.002 \pm 0.002$ for the contrast likelihood.

Errors of the lens model act on the deflection, and add $s^2 \hat
A_{ki}^{-1} \hat A_{ki}^{-\T}$ to the covariance of image $i$, a term that
depends on $\lambda$. Equation~\eqref{eq:LC_noise} still applies, and is
calibrated in a linear model at moderate noise and number of families;
when the deflection errors dominate and $K$ is large, the result depends on
the reference, which should then approximate the total errors
(Appendix~\ref{app:toys}). We regard this as a limitation of the
construction.

\subsection{What the contrast likelihood assumes}
\label{sec:contrast_prior}

Completing the contrasts with the source component $v_k = B_k^{-1/2} W_k^\T
y_k$, $(u_k, v_k)$ is a rotation of $y_k$ for every $\lambda$, and the data
density factorizes exactly,
\begin{equation}
  P(D_k \mid \lambda) = |\Prec_k|^{1/2} \, \LC_k(\lambda) \int \Normal\bigl(v_k; B_k^{1/2}
  \beta_k, I_2\bigr) \, P(\beta_k \mid \lambda) \, \dd^2\beta_k .
  \label{eq:factorization}
\end{equation}
Using $\LC_k$ alone amounts to taking the integral independent of $\lambda$,
which holds if and only if the prior density of $B_k^{1/2} \beta_k$ does not
depend on $\lambda$ (Appendix~\ref{app:derivations}). The choice that adds
no information on the source population is the flat one, that is,
\begin{equation}
  P(\beta_k \mid \lambda) \propto |B_k(\lambda)|^{1/2} ,
  \label{eq:implicit_prior}
\end{equation}
the Jeffreys prior without its normalization. In the linear model this is
exact. It is the analogue of the result of \citet{Harville1974} that REML is
the marginal likelihood with a flat prior on the fixed effects; here the
flat prior is on the whitened coordinate rather than on $\beta_k$.

The contrast likelihood therefore does not eliminate the source prior: it
replaces it with the unique prior that makes the source-plane component of
the data uninformative on $\lambda$. Only two of the $2I_k$ dimensions of
each family are discarded, and they inform on $\lambda$ only through a
selection model that is not available. The implicit prior is not neutral:
it is, approximately, the $a = 1$ selection of Sect.~\ref{sec:magbias}
without its normalization, and the contrast likelihood agrees with a physical selection
model when that normalization, close to $|\Reg_k(\lambda)|$, is nearly
constant over the posterior, as the mocks and RXJ2248 confirm
(Sects.~\ref{sec:mocks} and \ref{sec:realdata}). In particular, adding
$-\log|\Sel_k|$ to $\log\LC_k$ does not give the selection model: $\LC_k$
already carries the $a = 1$ prior, whose normalization is close to
$|\Reg_k|$, and the term would graft the normalization of the $a = 0$
prior onto it. What the construction gains is invariance and
calibration: $\LC_k$ is invariant under the mass-sheet transformation and
under any reparametrization of the source, which a flat prior on $\beta_k$
is not \citep{CoxReid1987}.

\subsection{Evidence}
\label{sec:contrast_evidence}

Since $\LC_k$ is normalized, $E^\mathrm{C} = \int P(\lambda) \prod_k
\LC_k(\lambda) \, \dd\lambda$ is well defined, and ratios can be read as
Bayes factors for the relative positions of the images within each family,
provided that the models use the same families and
images, that $P(\lambda)$ is proper, and that free errors are treated with
Eq.~\eqref{eq:LC_noise}. With fixed errors the factor $2\pi
|\Prec_k|^{-1/2}$ is common to all models, and Bayes factors computed with
the profile likelihood coincide with those of the contrasts. Evidences
obtained with different treatments of $\beta_k$ differ by constants and must
not be compared. With the default prior, instead, each family adds the
arbitrary term $-\log(2\pi |B_{k0}|^{-1/2})$, which depends on the width of
the prior. We have not tested model selection with $E^\mathrm{C}$ here:
the property follows from the normalization alone.

\subsection{The image-plane analysis}
\label{sec:contrast_ip}

In the image-plane analysis, $\beta_k$ is sampled, the exact
likelihood~\eqref{eq:L_IP} is used, and the sampler marginalizes $\beta_k$
numerically. With a flat prior on $\beta_k$, this marginalization produces,
in the Laplace approximation, the same Occam factor $2\pi |B_k|^{-1/2}$ as
Eq.~\eqref{eq:LG}. The contrast likelihood is recovered by multiplying the
integrand by the weight
\begin{equation}
  w_k(\beta_k; \lambda) = |B_{\mathrm{ref},k}|^{1/2} = \Biggl| \sum_{i=1}^{I_k} A_{ki}^{-\T}
  \Prec_{\mathrm{ref},ki} A_{ki}^{-1} \Biggr|^{1/2} ,
  \label{eq:weight_ip}
\end{equation}
that is, by the square root of the determinant of the source-plane precision
of Eq.~\eqref{eq:Bk}, computed with the reference precisions and with the
Jacobians $A_{ki}$ at the predicted images matched to the observed ones,
which depend on $\beta_k$. With fixed errors, $\Prec_{\mathrm{ref},ki} =
\Prec_{ki}$ and the weight cancels the Occam factor: the marginal over
$\beta_k$ is Eq.~\eqref{eq:LC} up to a constant. With free errors it is
Eq.~\eqref{eq:LC_noise}. Beyond the Laplace approximation, the exact
image-plane likelihood is used. The weight is the Jeffreys prior
without its normalization; equivalently, it is a proper joint prior on
$(\lambda, \beta_k)$ whose $\lambda$ marginal is $P(\lambda)$ times a normalization like the
$Z_k(\lambda)$ of Eq.~\eqref{eq:LJ}, restricted to the matched images,
or an integrated likelihood with a weight function
\citep{BergerLiseoWolpert1999}. It needs two additions
(Appendix~\ref{app:imageplane}): a wall, which rejects any source for which
an observed image has no counterpart that is an exact solution of the lens
equation, so that the observed images actually exist, since otherwise the weight, which grows
toward the caustic, lets the posterior leak beyond it; and a floor on
$|\det A_{ki}|$ at the position error of the image, without free constants,
which removes spikes of the weight that would trap the sampler. A normalized
alternative, which samples one image of each family instead of the source
(an image-plane anchor), agrees with it within 0.17 half-widths on RXJ2248
and on the mocks and mixes better, at 1.6 times the cost (Appendix~\ref{app:imageplane}).

\subsection{Implementation}
\label{sec:contrast_recipes}

All the forms above follow one rule: remove $\beta_k$ as with a flat prior,
and multiply the result by $|B_{\mathrm{ref},k}|^{1/2}$, the source-plane
precision of the family computed with fixed reference errors. With fixed
errors this cancels the Occam factor. In practice, for each family $k$:

\paragraph{Source plane.} Compute $B_k$, $\bar\beta_k$, and $\chi^2_k$ as in
Eq.~\eqref{eq:Bk}, and use
\begin{equation*}
  \log \LC_k = -\tfrac{1}{2} \chi^2_k - (I_k - 1) \log 2\pi .
\end{equation*}
Compared with the default, Eq.~\eqref{eq:LG}, this drops the term
$-\frac{1}{2} \log|B_k|$ and the prior on $\beta_k$. Codes that minimize the
source-plane $\chi^2_k$ with tensor weights already use this likelihood, up to
the constant, which matters only for evidences.

\paragraph{Fast image plane.} The same, with $\chi^2_k$ replaced by the
image-plane $\chi^2$, $\sum_i (\hat\theta_{ki} - \theta_{ki})^\T \Prec_{ki}
(\hat\theta_{ki} - \theta_{ki})$, of the images $\theta_{ki}$ predicted for
the source at $\bar\beta_k$.

\paragraph{Image plane.} The recipe has four steps.
\begin{enumerate}
\item Sample $\beta_k$ with a flat prior on a fixed region of area $V_k$
  that contains the source, without any other term that depends on
  $\beta_k$.
\item For each proposed $(\lambda, \beta_k)$, solve the lens equation and
  match the predicted images to the observed ones. If an observed image has
  no counterpart that is an exact solution of the lens equation, reject the
  point (log-density $-\infty$), instead of penalizing it.
\item Add to the logarithm of Eq.~\eqref{eq:L_IP} the log-weight $\frac{1}{2}
  \log|B_{\mathrm{ref},k}|$ of Eq.~\eqref{eq:weight_ip}, with $A_{ki}$ the
  Jacobians at the matched predicted images and $\Prec_{\mathrm{ref},ki} =
  \Prec_{ki}$ for fixed errors.
\item Before inverting $A_{ki}$, rescale its smaller singular value so that
  $|\det A_{ki}|$ becomes $[(\det A_{ki})^2 + \sigma_{ki}^2 |\nabla \det
  A_{ki}|^2]^{1/2}$, with $\sigma_{ki}$ the position error of the image and
  the gradient computed, for example, by finite differences.
\end{enumerate}
The marginal over $\beta_k$ is then Eq.~\eqref{eq:LC_noise}, times the
constant $|\Prec_{\mathrm{ref},k}|^{1/2} / V_k$.

\paragraph{Free errors.} With image precisions $\Prec_{ki}(s)$ depending on
noise parameters $s$, the source-plane form becomes
\begin{equation*}
  \log \LC_k = -\tfrac{1}{2} \chi^2_k + \tfrac{1}{2} \log|\Prec_k|
  - \tfrac{1}{2} \log|B_k| + \tfrac{1}{2} \log|B_{\mathrm{ref},k}| +
  \text{const} ,
\end{equation*}
with $\chi^2_k$, $\Prec_k$, and $B_k$ computed with $\Prec_{ki}(s)$, and
$B_{\mathrm{ref},k}$ with the reference precisions, for example the catalog
errors. The first three terms are the flat-prior marginal, and only the last
is new. The fast image-plane form uses the image-plane $\chi^2$, and the
image-plane recipe is unchanged, with $\Prec_{ki}(s)$ in
Eq.~\eqref{eq:L_IP} and the reference precisions in the weight.

\paragraph{Mixed analyses and evidences.} Since all the forms are the same
likelihood up to constants, families can be analyzed with different schemes
in the same fit, for example those with $\epsSP \ge 0.15$ in the image plane
(Sect.~\ref{sec:epssp}). To compare evidences, keep the constants as
written, and use for each family the same scheme and the same $V_k$ in all
the models.

Table~\ref{tab:variants} summarizes the treatments of the source position
compared in the rest of the paper.

\begin{table*}
  \caption{Treatments of the source position.}
  \label{tab:variants}
  \centering
  \begin{tabular}{llll}
    \hline\hline
    Name & Family likelihood $\Like_k(\lambda)$ & Equation & Used in \\
    \hline
    default & $\LP_k \, 2\pi |B_k|^{-1/2} \, \Normal(\bar\beta_k;
      \hat\beta_{k0}, B_k^{-1} + B_{k0}^{-1})$ & \eqref{eq:LG} & all \\
    contrast & $\propto \LP_k$; weight $|B_{\mathrm{ref},k}|^{1/2}$, wall,
      floor in the image plane & \eqref{eq:LC}, \eqref{eq:LC_noise},
      \eqref{eq:weight_ip} & all \\
    selection & $\LP_k \, 2\pi |B_k|^{-1/2} \, p_{\Sel,k} / |\Sel_k|$ &
      \eqref{eq:LS} & toys, mocks, RXJ2248 \\
    Jeffreys & $\LP_k \, 2\pi \, p_{\Sel,k} / Z_k$, with $Z_k$ exact or
      $\propto |\Reg_k|$ & \eqref{eq:LJ} & toys \\
    hierarchical & $\beta_k \sim \Normal(0, s_\beta^2 I_2)$, $s_\beta$
      marginalized & -- & toys \\
    Harville REML & $\LP_k \, 2\pi (|X_k^\T X_k| / |B_k|)^{1/2}$ & -- &
      linear model \\
    \hline
  \end{tabular}
  \tablefoot{The default uses $B_{k0} = (1000'')^{-2} I_2$; the selection
  variant is the exact model for sources uniform in $\Sel_k$; the
  hierarchical variant has one log-uniform scale $s_\beta$ per source plane.
  In the toys all variants include $p_{\Sel,k}$.}
\end{table*}
\label{sec:contrast}}

\section{Tests in toy models}
\label{sec:toys}

We compare the likelihoods of Table~\ref{tab:variants} in models where the
selection is known exactly and the posterior can be computed on a grid. All
toys use the linearized family, point sources, and isotropic errors
$\sigma$, with lengths in units of $\theta_\mathrm{E}$
(Appendix~\ref{app:toys}). Toy A is a circular power law with free
Einstein radius and slope $\gamma$; sources are uniform within the radial
caustic, and the two outer images are observed. Toy B is an isothermal
sphere with external shear and a free mass sheet $\ksheet$, with sources at
two redshifts and images observable only outside the lens galaxy. For each
configuration $(\sigma, K)$ we analyze 500 realizations, either at a fixed
truth or with simulation-based calibration \citep[SBC;][]{Talts2018}, in
which the truth is drawn from the prior and the exact posterior has nominal
coverage. For each parameter we compute $z = (m - \lambda_\mathrm{true}) /
h$, with $m$ the posterior median and $h$ the half-width of the 68\%
interval (equal to the standard deviation for a Gaussian posterior; we quote
all biases and shifts in these units), and report its mean $\langle z \rangle$ and the coverage $C_{68}$.

\begin{figure}
  \centering
  \includegraphics[width=\hsize]{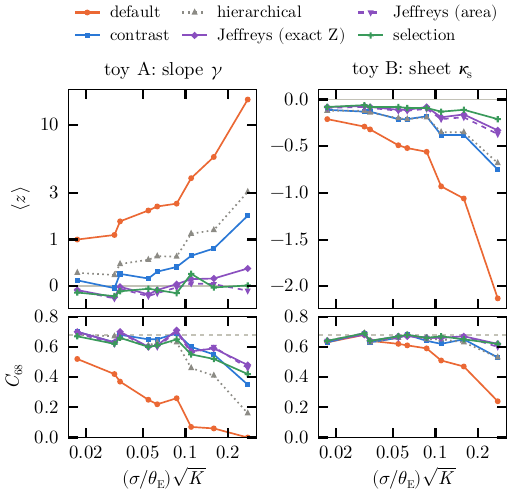}
  \caption{Bias and coverage in the toy models against
  $(\sigma/\theta_\mathrm{E})\sqrt{K}$. \textit{Top}: mean standardized
  error $\langle z \rangle$ of the slope $\gamma$ (toy A) and of the sheet
  $\ksheet$ (toy B). \textit{Bottom}: coverage $C_{68}$ (nominal value
  dashed). Treatments as in Table~\ref{tab:variants}; with known noise
  the contrast likelihood is proportional to the profile likelihood. Each
  point is one $(\sigma, K)$ configuration, 500 realizations with SBC; the
  vertical scale of the top-left panel is logarithmic above
  $|\langle z \rangle| = 1$.}
  \label{fig:toys}
\end{figure}

Figure~\ref{fig:toys} shows the results. The default is biased in the
predicted direction, toward smaller magnifications, and the bias grows
roughly as $(\sigma/\theta_\mathrm{E})\sqrt{K}$: at $\sigma = 0.05$ and $K =
30$ it reaches $\langle z \rangle = +15.0$ in toy A and $-2.1$ in toy B,
with $C_{68} = 0.00$ and $0.24$. The intervals are shifted, not too narrow.
The Jeffreys prior with its normalization, exact or approximated by the
image-plane area, is within 0.3 half-widths of the exact selection model, with
the same coverage. Its advantage over the contrast likelihood comes entirely
from the normalization $Z_k$, that of the $a = 1$ selection model: it
therefore requires the selected regions, which are not available for real
catalogs (Sect.~\ref{sec:not_available}), and in clusters, where $Z_k$ varies
little over the posterior, it reduces to the contrast likelihood
(Sect.~\ref{sec:contrast_prior}). Finally, a hierarchical prior that learns only the scale of the
source distribution performs no better than the contrast likelihood. The
contrast likelihood removes most of the bias but leaves a residual at the
largest $(\sigma/\theta_\mathrm{E})\sqrt{K}$, $+1.85$ in toy A and $-0.75$ in
toy B, three to eight times smaller than the default; for
$(\sigma/\theta_\mathrm{E})\sqrt{K} < 0.07$ it is within $0.25$ of zero. Even
the selection model shows residuals of up to 0.16 there, from the
linearization shared by all variants.

The residual of the contrast likelihood comes from the non-linearity of the
lens mapping: the Jacobians change across the source plane, so the
contrasts are independent of $\beta_k$ only to first order, and the
selection leaks into them. To separate this effect from the construction, we
use a linear model in which two images per family are exact affine functions
of the source, with $\lambda$-dependent matrices, and the sources follow
populations whose scale depends on $\lambda$
(Appendix~\ref{app:toys}). There, the contrast likelihood is calibrated in
all 24 configurations tested, for uniform and Gaussian populations and for
equal and unequal errors ($|\langle z \rangle| \le 0.17$, $C_{68} =
0.63$--$0.73$), and is indistinguishable from the exact posterior. The
default is biased by up to 14.6 half-widths, and the Harville form of REML, with
unequal errors, by up to 1.6 half-widths: whitening the contrasts is essential.
With a free deflection systematic, Eq.~\eqref{eq:LC_noise} is calibrated for
the lens parameters and the systematic, while the profile likelihood
collapses onto a vanishing systematic.

In summary, the contrast likelihood is calibrated in the linear model for
any source population, and its residual in the lensing toys, an effect of the
non-linearity, is several times smaller than the bias of the default. On the
realistic mocks of the next section it is not detected.
\label{sec:toys}}


\section{Mock clusters}
\label{sec:mocks}

\subsection{Mocks and fits}
\label{sec:mock_setup}

The mocks reproduce a realistic cluster with a known truth: the lens model of
RXJ2248 (Sect.~\ref{sec:realdata}; \citealt{Bergamini2019}), with two dark-matter halos, three gas
components, and 222 members on scaling relations, at the median of its
contrast posterior. For each mock we draw $K$ sources at
redshifts taken from the real catalog, uniformly in the selected regions
$\Sel_k(\lambda_\mathrm{true})$: sources with at least two observable images,
that is, images within the field of the real catalog (with a $10''$ margin),
outside masks of $0.5''$ around the members and $3''$ around the brightest
cluster galaxy, and with $|\mu| \ge 10^{-0.8}$. The images are found by
solving the lens equation on a $0.25''$ grid, refined to $10^{-6}{}''$, and Gaussian noise $\sigma$ is added to
their positions. We use five configurations, $K = 20$, 40, and 80 at $\sigma =
0.48''$ (the error of the real catalog) and $K = 40$ and 80 at $\sigma =
0.20''$, with 20 mocks each; the families have 3.2 images on average. For a cluster
we define the effective Einstein radius $\theta_\mathrm{E} = (\mathcal{A} /
\pi)^{1/2}$, with $\mathcal{A}$ the area enclosed by the tangential critical
curve for a source at $z \simeq 1.8$: $30.4''$ for this truth.
Appendix~\ref{app:mocks} describes the generation and its checks.

We fit each mock with the default and with the contrast likelihood, at fixed
cosmology and with uniform priors containing the truth.\footnote{With a fixed
truth, any informative prior pulls the posterior away from it, even for the
exact likelihood. The real model has a Gaussian prior on the velocity
dispersion of the members, which alone predicts $\langle z \rangle \simeq
+0.6$ on that parameter.} Families with $\epsSP \ge 0.15$ at the truth (about
11.5\% of the families of these mocks; Sect.~\ref{sec:epssp}) are analyzed in the image plane, the others with
the fast image-plane analysis. The posteriors are sampled with Markov chain
Monte Carlo. 99 of the 100 mocks converge with both likelihoods, with rank-normalized split $\hat R
\le 1.10$ for every parameter \citep{GelmanRubin1992, Vehtari2021} and bulk
effective sample sizes above 2000. Refitting the most slowly mixing mocks with chains three
times longer changes every pooled result by at most $0.04$, and a fit of one
mock with an independent algorithm agrees within $0.05$ half-widths. As in Sect.~\ref{sec:toys}, we report $z = (m - \lambda_\mathrm{true})
/ h$ pooled over the mocks.

\subsection{Bias of the lens parameters}
\label{sec:mock_bias}

\begin{figure*}
  \centering
  \includegraphics[width=\hsize]{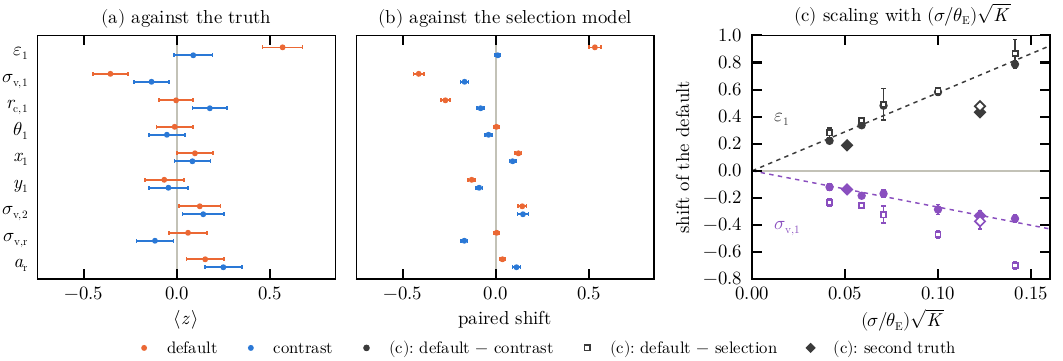}
  \caption{Lens-parameter bias in the mock clusters. (a) Mean standardized
  error $\langle z \rangle$ of the main lens parameters over 99 mocks, for
  the default (orange) and the contrast likelihood (blue), with standard
  errors. (b) Paired shifts, in posterior half-widths, of the default and of
  the contrast likelihood from the exact selection model (32 mocks), that is,
  the median of each likelihood minus that of the selection model. (c)
  Paired shift of the default from the contrast likelihood (filled
  symbols, all mocks) and from the selection model (open symbols), for the
  ellipticity $\varepsilon_1$ and the velocity dispersion $\sigma_{\mathrm{v},1}$ of
  the main halo, averaged over each configuration $(K, \sigma)$, against
  $(\sigma/\theta_\mathrm{E})\sqrt{K}$ with the effective Einstein radius
  $\theta_\mathrm{E} = 30.4''$ (Sect.~\ref{sec:mock_setup});
  the dashed lines are proportional fits, as predicted by
  Eq.~\eqref{eq:scaling}. Diamonds: the second truth of
  Sect.~\ref{sec:syn1} ($K = 40$, $\theta_\mathrm{E} = 24.8''$; filled:
  from the contrast likelihood, open: from the selection model), not used
  in the fits. Main halo: $\varepsilon_1$ ellipticity, $\sigma_{\mathrm{v},1}$
  velocity dispersion, $r_{\mathrm{c},1}$ core radius, $\theta_1$ position angle, $(x_1,
  y_1)$ center; $\sigma_{\mathrm{v},2}$ velocity dispersion of the second halo;
  $\sigma_\mathrm{v,r}$, $a_\mathrm{r}$ reference velocity dispersion and cut
  radius of the members.}
  \label{fig:mock_bias}
\end{figure*}

Figure~\ref{fig:mock_bias}a shows the pooled $z$ of the lens parameters. The
default is biased mainly on the ellipticity of the main halo, $\langle z
\rangle = +0.57 \pm 0.11$, and on its velocity dispersion, $-0.36 \pm 0.09$.
The contrast likelihood gives $+0.09 \pm 0.10$ and $-0.14 \pm 0.09$, and is
consistent with no bias in every parameter except two. The core radius of the
main halo, $+0.18 \pm 0.09$, is discussed in Sect.~\ref{sec:s1_residual}. The
cut radius of the members, $+0.25 \pm 0.10$, is the least constrained
parameter of the model (median posterior half-width 15\%), and it is
strongly anticorrelated with their velocity dispersion (correlation
$-0.76$); the two offsets have opposite signs, so that the mass scale of the
members is unbiased. In both cases the 68\%
coverage is close to nominal: the default's intervals are shifted, not too
narrow, so nothing in the default fits signals the bias.

For these mocks the exact selection model, Eq.~\eqref{eq:LS} with the
selected areas computed on a coarse grid (Appendix~\ref{app:selection_area}),
is available. We fitted it on 32 mocks: 19 with $K = 40$ and $\sigma =
0.48''$, and two to four in each of the other configurations.
Figure~\ref{fig:mock_bias}b shows
the paired shifts, that is, the differences of the medians on the same data,
in half-widths. The default differs from the selection model by $+0.53 \pm
0.03$ on the ellipticity, $-0.42 \pm 0.03$ on the velocity dispersion, and
$-0.27 \pm 0.02$ on the core radius; pooled over these mocks, the contrast
likelihood differs by at most $0.19$ in any parameter. Its differences lie along the two
near-degeneracies of the model, where the data constrain it least: mass
exchanged between the two halos ($\sigma_{\mathrm{v},1}$ and $\sigma_{\mathrm{v},2}$ move in opposite
directions, with the centers), and the trade-off between $\sigma_\mathrm{v,r}$
and $a_\mathrm{r}$ (correlation $-0.76$), which leaves the mass scale of the
members unchanged ($+0.05 \pm 0.03$). The largest difference within one
configuration is on $\sigma_{\mathrm{v},1}$ at $K = 80$ and $\sigma = 0.48''$, where only
two selection fits are available: there the default differs from the
selection model by $-0.70$ and from the contrast likelihood by $-0.35$
(Fig.~\ref{fig:mock_bias}c), again along the exchange of mass between the
halos. Measured with the posterior covariance, in a separate run of the
selection model on 19 mocks with $K = 20$, the mean difference from the
selection model is $0.25$ for the contrast likelihood and $0.57$ for the
default, and
the contrast likelihood agrees with it within $0.09$ on every derived quantity
(Sect.~\ref{sec:derived}). The default instead differs along well-constrained
directions, which is why it shifts the derived quantities. The selection
model costs 10--12 times more.

The size of the effect follows Eq.~\eqref{eq:scaling}. The paired shift of
the ellipticity from the selection model is $0.60$ at $\sigma = 0.48''$ and
$0.33$ at $\sigma = 0.20''$, a ratio of 1.8; for the velocity dispersion the
ratio is 1.9. The prediction is 2.1: a factor 2.4 from $\sigma$, reduced by
$\sqrt{K}$ because the $\sigma = 0.20''$ mocks do not include $K = 20$.
Figure~\ref{fig:mock_bias}c shows the full dependence on
$(\sigma/\theta_\mathrm{E})\sqrt{K}$ over the five configurations: the
shift of the ellipticity grows in proportion to it, within 20\% over a
factor of 3.4, and is the same whether measured from the contrast
likelihood or from the selection model.

\subsection{A second truth}
\label{sec:syn1}

To check that these results are not specific to the RXJ2248 model, we
repeated the test on a synthetic cluster built to differ from it in every
respect: a bimodal merger with two halos of comparable mass (velocity
dispersions 900 and $780~\mathrm{km\,s^{-1}}$, $46''$ apart), external
shear, lens redshift 0.45, 150 synthetic members, and sources at redshifts
1--6, for $\theta_\mathrm{E} = 24.8''$ and 16 free parameters
(Appendix~\ref{app:mocks}, Table~\ref{tab:syn1}). We generated 20 mocks with $K = 40$ at each of
$\sigma = 0.48''$ and $0.20''$, with the same rules and fits as above; all
fits converge ($\hat R \le 1.08$, effective sample sizes above 2000). At
$\sigma = 0.48''$ the default is again biased: the ellipticity of the main
halo has $\langle z \rangle = +0.69 \pm 0.15$, and a joint test over all
parameters rejects zero bias ($p = 0.005$). The contrast likelihood has
$|\langle z \rangle| \le 0.30$ in every parameter ($p = 0.32$). Against the
exact selection model, fitted on eight of the mocks, the default differs by
$+0.48 \pm 0.03$ on the ellipticity, $-0.37 \pm 0.06$ on the velocity
dispersion, and $-0.63 \pm 0.05$ on the core radius of the main halo, with
the same signs as for RXJ2248, while the contrast likelihood stays within
$0.12$ in every parameter. Between the two noise levels the shifts of the
default from the contrast likelihood scale by 2.3--2.5, against 2.4
predicted. Figure~\ref{fig:mock_bias}c shows that they are proportional to
$(\sigma/\theta_\mathrm{E})\sqrt{K}$ here too; the coefficient depends on the
model, as Eq.~\eqref{eq:scaling} allows: it is the same for the velocity
dispersion and about 40\% smaller for the ellipticity. The derived
quantities follow the same pattern as for RXJ2248 (Fig.~\ref{fig:derived}).
The bias of the default is therefore a property of the likelihood, not of
one cluster.

\subsection{Finite-noise residuals}
\label{sec:s1_residual}

The core radius shows a residual of $+0.18$ with the contrast likelihood but
not with the default. Three tests show that it is a property of the correct
posterior at finite noise, not of the contrast likelihood. First, the exact
selection model has the same offset, larger by $0.08$ than that of the
contrast likelihood. Second, analyzing every family in the image plane changes it by
less than $0.04$ half-widths. Third, we refitted 20 mocks with the same
sources and noise realizations scaled down by a factor of 4. All differences
between contrast and default then shrink by the same factor, as expected for
an absolute shift of second order in the position errors (proportional to
$\sigma^2$, hence to $\sigma$ in half-widths), and the offset of the core radius splits into a part
common to all likelihoods (the particular noise realizations of these mocks)
and a part that falls in proportion to $\sigma$, $+0.15 \pm 0.05$ half-widths
at $\sigma = 0.48''$. The same decomposition gives the default's bias on the
ellipticity as a term of the same kind, about five times larger ($+0.73$):
the hidden-prior bias is itself a finite-noise effect, which vanishes only
as $\sigma \to 0$, as Eq.~\eqref{eq:scaling} predicts.

The derived quantities of Sect.~\ref{sec:derived} show a residual of the same
nature in the sparsest configuration. With $K = 20$ and $\sigma = 0.48''$,
the contrast likelihood gives $\langle z \rangle = -0.30 \pm 0.25$ for the
mean surface density within $50''$ and $-0.27 \pm 0.19$ for magnifications
$3 < |\mu| < 10$, less than half the default's $-0.79$ and $-0.72$. The exact
selection model gives the same values: on 19 mocks, the paired shifts of the
contrast likelihood from it are at most $0.09$ half-widths on every derived
quantity, against $0.30$--$0.53$ for the default. The residual is therefore a
property of the correct posterior, and it comes from the unknown source
positions. In 20 further mocks with the family configuration of RXJ2248, a
fit with the sources fixed at their true positions changes the
magnifications, the mass within $50''$, and the longest time delays by at
most $0.04$ half-widths when the noise is reduced by a factor of 4, while
with the default and the contrast likelihood, where the sources are unknown,
their $\langle z \rangle$ changes by $0.2$--$0.8$.


\section{Impact on derived quantities and $H_0$}
\label{sec:derived}

\begin{figure*}
  \centering
  \includegraphics[width=\hsize]{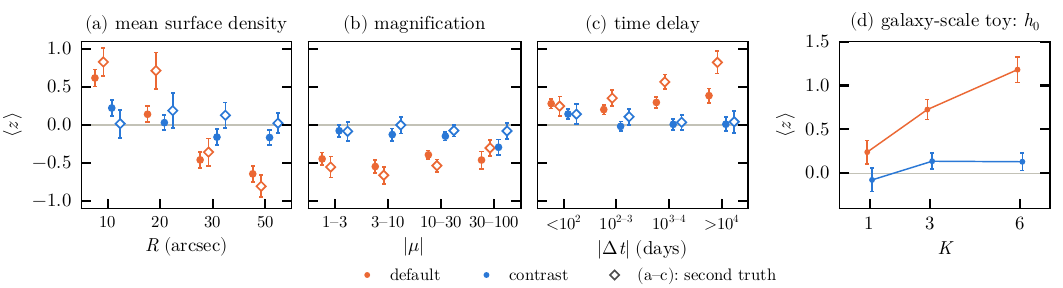}
  \caption{Impact on derived quantities. (a--c) Mean standardized error
  of the mean surface density within a radius $R$ of the main-halo center,
  of the
  magnifications, and of the time delays at the true image positions,
  binned by their true values, over 99 mock clusters, for the default
  (orange) and the contrast likelihood (blue); diamonds: the 20 mocks of
  the second truth (Sect.~\ref{sec:syn1}) with $K = 40$ and $\sigma =
  0.48''$. (d) Mean standardized error
  of $h_0$ in a galaxy-scale lens with a free external mass sheet, against
  the number of families $K$ (20 realizations each). Error bars are
  standard errors.}
  \label{fig:derived}
\end{figure*}

Lens models are used through derived quantities: the mass profile, the
magnifications of background sources, and the time delays.
Figures~\ref{fig:derived}a--c show them for the mocks of
Sect.~\ref{sec:mocks}, evaluated at the true image positions. The default
tilts the mass profile: the mean surface density within $10''$ is high by
$\langle z \rangle = +0.62 \pm 0.11$, and within $50''$ low by $-0.64 \pm
0.11$. Magnifications are underestimated, $-0.55 \pm 0.08$ for $3 < |\mu| <
10$ and $-0.39 \pm 0.06$ for $10 < |\mu| < 30$, and time delays are too long,
$+0.30 \pm 0.07$ for delays of $10^3$--$10^4$ days and $+0.39 \pm 0.10$ above
$10^4$ days. At $\sigma = 0.48''$, the biases reach $0.6$--$1.0$ half-widths
and the 68\% coverage drops to $0.52$--$0.61$. Pooled over all configurations,
the contrast likelihood is within about $0.2$ of zero for all these
quantities, with nominal coverage, except in the sparsest bin, $30 < |\mu| <
100$, where it gives $-0.29 \pm 0.10$ against $-0.46 \pm 0.11$ for the
default. The pattern is the one expected from Sect.~\ref{sec:hidden}: the
hidden prior penalizes magnification, and since several source redshifts break
the pure mass sheet, it acts along the slope of the profile. In relative terms
the biases are small, below 1\% for most magnifications, but they are coherent
across the whole field and comparable to the statistical errors that are
quoted. The second truth (diamonds) shows the same pattern bin by bin: with
the default, $+0.83 \pm 0.19$ within $10''$, $-0.81 \pm 0.15$ within $50''$,
$-0.66 \pm 0.11$ for $3 < |\mu| < 10$, and $+0.83 \pm 0.15$ for delays above
$10^4$ days; with the contrast likelihood, at most $0.19$ from zero in every
bin.

Time delays are where the mass sheet matters most. A sheet $\ksheet$ leaves
the images unchanged and rescales every delay by $1 - \ksheet$, so that
images and delays alone constrain only $h_0 / (1 - \ksheet)$, with $h_0 =
H_0 / (100\,\mathrm{km\,s^{-1}\,Mpc^{-1}})$. Along this degeneracy the
default prior contributes a factor $(1 - \ksheet)^{2K}$, that is, a prior
$\propto h_0^{2K}$. To isolate the effect we use a galaxy-scale toy: a
power-law ellipsoid with fixed slope and external shear, plus a free sheet,
with one quadruply imaged source with three measured delays and $K - 1$
families with positions only, all at the same redshift, so that the
degeneracy is exact. The priors are flat, $-0.2 < \ksheet < 0.3$ and $0.4 <
h_0 < 1.2$, and the truth is $\ksheet = 0$, $h_0 = 0.7$.
Figure~\ref{fig:derived}d shows that the default bias on $h_0$ grows with
the number of families: $+0.24$, $+0.73$, and $+1.18$ half-widths for $K =
1$, 3, and 6, with a 68\% coverage of only $0.40 \pm 0.11$ at $K = 6$,
where the default also reports an error 35\% smaller than the contrast
likelihood and ``measures'' $\ksheet = -0.13 \pm 0.08$. The contrast
likelihood leaves the degeneracy open, as it must, with biases of at most
$0.14$; its coverage, 0.90--1.00, exceeds the nominal value because the
posterior along the exact degeneracy is bounded by the prior box on
$\ksheet$ rather than by the data. The size of the default's bias also
depends on that box, since its factor $h_0^{2K}$ pushes the posterior toward
the edge of the allowed range. This toy is an illustration: in real galaxy-scale analyses,
kinematics and extended arcs constrain the mass sheet, and the effect is
diluted. In clusters, where tens of families share the same mass model and
the mass sheet is broken only by the spread of source redshifts, it is not.


\section{When the source-plane shortcut fails}
\label{sec:epssp}

All the likelihoods of this paper rely, in the source-plane and fast
image-plane analyses, on the linearization of Sect.~\ref{sec:linearized}.
For families close to a caustic it can fail badly: the source position
$\bar\beta_k$ estimated in the source plane can be several standard
deviations from the one that best fits the images, and the images predicted
from it can miss the observed ones, or change in number. We flag these
families with a cheap diagnostic. For a source displacement $\delta\beta$ on
the 1$\sigma$ ellipse of $B_k$, image $i$ moves by $\hat A_{ki}^{-1}
\delta\beta$ in the linearized mapping; the second-order term neglected by
the linearization is $r_{ki} = \frac{1}{2} \mathcal{T}_{ki}[\hat A_{ki}^{-1}
\delta\beta, \hat A_{ki}^{-1} \delta\beta]$, with $\mathcal{T}_{ki}$ the
second derivative of the lens mapping at the image. We define
\begin{equation}
  \epsSP = \max_i \max_{\delta\beta} \bigl( r_{ki}^\T B_k r_{ki}
  \bigr)^{1/2} ,
  \label{eq:epssp}
\end{equation}
the neglected term in units of the source-position uncertainty, with the
maximum over a set of directions (64 in our tests).

\begin{figure}
  \centering
  \includegraphics[width=\hsize]{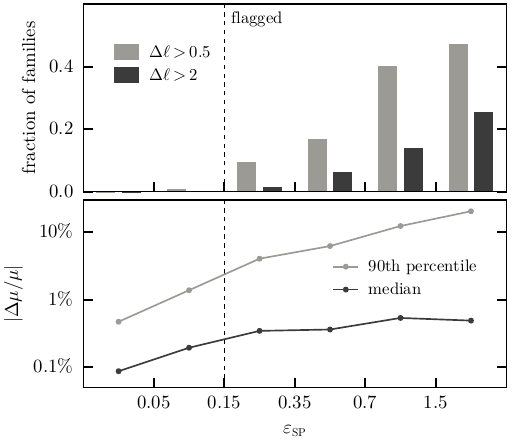}
  \caption{The source-plane shortcut against $\epsSP$. (a) Fraction of
  families whose image-plane log-likelihood at $\bar\beta_k$ is below its
  maximum over the source position by $\Delta\ell > 0.5$ and $> 2$, at the
  true lens, over 10\,400 mock families. (b) Relative change of the
  posterior median of $|\mu|$ at each image when all families are analyzed
  with the fast image-plane analysis instead of analyzing the flagged ones
  in the image plane (38 mocks, contrast likelihood): median and 90th
  percentile. The dashed line marks the threshold $\epsSP = 0.15$.}
  \label{fig:epssp}
\end{figure}

We calibrated $\epsSP$ on the 10\,400 families of 200 mocks generated as
in Sect.~\ref{sec:mocks}, half of them with magnification-biased sources
($a = 1$, Sect.~\ref{sec:magbias}), comparing, at the true
lens parameters, the image-plane log-likelihood of the family at
$\bar\beta_k$ with its maximum over the source position, $\Delta\ell$, and
calling a family harmful when $\Delta\ell > 2$. The fraction of harmful
families grows smoothly with $\epsSP$, from 0.01\% below 0.05 to 26\% above
1.5 (Fig.~\ref{fig:epssp}a), so $\epsSP$ is a screening statistic rather than a predictor: it is a
worst case over directions and images, and half of the harmful families
involve a change in the number of predicted images, which no local measure
can anticipate. A threshold $\epsSP \ge 0.15$ flags 13\% of these families (11.5\% of
those with $a = 0$) and
catches 96\% of the harmful ones. We analyze the flagged families in the
image plane, which removes the problem at a modest cost.

The impact on the predictions is small for most images and large for a few.
Comparing, on 38 mocks, fits with all families in the fast image-plane
analysis with fits where the flagged families are in the image plane
(Fig.~\ref{fig:epssp}b), the magnifications at the unflagged images differ
by a median of 0.1\% (0.6\% at the 90th percentile), while those at the
flagged images differ by 0.4\% in the median and by 7\% at the 90th
percentile. On one further mock the all-fast fit was catastrophic, with
lens parameters many half-widths from the truth, for both likelihoods. The choice of likelihood and that of the analysis scheme are
independent: the bias of the default is the same with or without the flagged
families in the image plane.

Any analysis shares the hidden prior when it samples $\beta_k$ with a fixed
prior or marginalizes it analytically, and avoids it when it profiles
$\beta_k$ with tensor weights. Scalar-magnification weights and centroid
estimates of $\beta_k$ are separate approximations, which we do not test
here. Every source-plane analysis relies on the same linearization, and
would benefit from the same diagnostic.


\section{A real cluster: RXJ2248}
\label{sec:realdata}

As an illustration on real data we use the cluster RXJ2248 (Abell~S1063),
whose model is the truth of the mocks of Sect.~\ref{sec:mocks}: 21 families
with 56 images at 21 distinct redshifts and position errors of $0.48''$
\citep{Bergamini2019}. With a free cosmology, the contrast likelihood
differs from the default by more than one posterior standard deviation on the
main halo ($+1.3$ on its core radius, $-1.2$ on its ellipticity) and by
$-0.6$ on $\Omega_\mathrm{m}$, with similar posterior widths. In the rest of
this section the cosmology is fixed ($\Omega_\mathrm{m} = 0.3$, $w_0 = -1$,
$h_0 = 0.7$), as in the mocks, and the four families with $\epsSP \ge 0.15$
are analyzed in the image plane. The shifts on the main halo are then
$+0.5$, $-0.75$, and $+0.5$ standard deviations on the core radius, the
ellipticity, and the velocity dispersion (Table~\ref{tab:rxj2248}). With the
default, the mean surface density within $10''$--$50''$ is 3--5\% higher,
the magnifications at the observed images are 3--7\% lower, and the time
delays between them are 2--5\% longer: shifts of 0.5--1.1 half-widths, in
the directions found in the mocks.

Against references conditioned on explicit selection models, with
magnification-bias exponents $a = 0$ and 1
(Appendix~\ref{app:selection_area}), the default is biased by 0.3--0.7
standard deviations on the main-halo parameters, always in the same
direction, while the contrast likelihood agrees with all references within
0.32; the references themselves depend little on the selection model.

The shifts of the derived quantities on RXJ2248 are about 2.5 times larger
than the mock average for $K \simeq 20$, at the same fixed cosmology. Mocks with the configuration of the real families (sources at
their best-fit positions, only the observed images) explain at most
20--40\% of the excess. The likely origin of the rest is that the real
residuals are dominated by errors of the lens model, correlated across the
field, rather than by independent measurement noise, a subject of the
companion paper.


\section{Recommendations and conclusions}
\label{sec:recommendations}
\label{sec:conclusions}

The unknown source positions of point-image families are nuisance
parameters, and the way they are removed is a prior on the lens model. The
usual Bayesian choice, a broad prior on $\beta_k$ independent of the lens,
adds to each family an Occam factor $\propto |B_k|^{-1/2}$ that penalizes
magnification, breaks the mass-sheet degeneracy by $(1 - \ksheet)^2$ per
family, and biases the lens parameters by an amount that grows, in units of
the posterior half-width, as $(\sigma/\theta_\mathrm{E})\sqrt{K}$. In mock
clusters with 20--80 families, built on two lens models as different as a
cluster with one dominant halo and a bimodal merger, the bias is about 0.5 posterior half-widths on
the main lens parameters and up to one half-width on the mass profile, the
magnifications, and the time delays; on RXJ2248 it is 0.3--0.7 standard
deviations against selection-conditioned references; in a galaxy-scale toy
with an external mass sheet it biases $H_0$ by more than one half-width with six
families. The credible intervals are shifted, not inflated, and nothing in a
single fit reveals the problem.

Every prior on the source positions is a model of how the families were
selected. The exact model, uniform (or magnification-weighted) over the
selected region of each family, removes the bias, but requires the caustics
at every redshift and a precise description of the detection, and is not
available for real catalogs. The contrast likelihood, the normalized
density of the whitened relative positions of the images within each family,
avoids the selection altogether. It agrees with the exact selection model
within about 0.2 half-widths on the mocks and within 0.32 standard deviations on
RXJ2248, is calibrated in a linear model for any source population, is invariant
under the mass-sheet transformation, and treats free noise parameters correctly;
being normalized, it also defines an evidence.

We therefore recommend the following, for any lens-modeling code.
\begin{enumerate}
\item In source-plane and fast image-plane analyses, use the contrast
  likelihood: with fixed errors, the profile likelihood $C_k
  \mathrm{e}^{-\chi^2_k/2}$ up to the constant of Eq.~\eqref{eq:LC}, without
  the factor $|B_k|^{-1/2}$ and without a prior on $\beta_k$; with free noise
  parameters, Eq.~\eqref{eq:LC_noise}, which costs nothing extra since
  $B_k$ is already computed (Sect.~\ref{sec:contrast_recipes}).
\item In image-plane analyses, where $\beta_k$ is sampled, add the
  weight~\eqref{eq:weight_ip}, with a wall that rejects sources for which an observed
  image has no exact counterpart, and a floor on the Jacobian determinants at
  the position errors (Sect.~\ref{sec:contrast_recipes}); check the
  convergence carefully when many families are analyzed this way.
\item Do not add a selection-area term to the contrast likelihood. Use an
  explicit selection model only where the selection is well known and
  $(\sigma/\theta_\mathrm{E})\sqrt{K}$ is large, as a refinement or a
  check.
\item Screen the source-plane linearization with $\epsSP$, and analyze the
  families above 0.15 in the image plane.
\item Compare evidences only between models fitted with the same treatment
  of the source positions and the same families.
\end{enumerate}
The contrast likelihood has a cost: it discards the two dimensions of each
family that carry information on the lens only through the selection, and
it keeps a residual in strongly non-linear toys, several times smaller than
the bias of the default but not negligible ($+1.85$ against $+15.0$
half-widths in the most extreme toy). On realistic clusters neither is
detectable, while the bias it removes is.

This paper corrects \PaperI, where the marginalized likelihood was
recommended because it is a normalized density with an evidence. That
requirement remains, and the contrast likelihood satisfies it without a
hidden prior. The results of \PaperI\ for the galaxy-scale lens
HE0435$-$1223 are unchanged by the contrast likelihood, as expected for a
single family with $(\sigma/\theta_\mathrm{E})\sqrt{K} \approx 10^{-3}$. Coherent errors of this kind, which grow with the size of the
data set rather than averaging out, will matter more as catalogs of
hundreds of images and time-delay measurements of lensed supernovae become
common. The companion paper deals with the other main source of coherent
error in cluster models, the mass that the model leaves out.

\section*{Data availability}
The mock catalogs, the posterior samples, and the scripts used for the
analyses and the figures of this paper are available from the author upon
reasonable request.


\bibliographystyle{aa}
\bibliography{refs}

\begin{appendix}
\nolinenumbers
\section{Notation}
\label{app:notation}

Table~\ref{tab:notation} lists the main symbols used in this paper.

\begin{table*}[h]
  \caption{Main symbols used in this paper.}
  \label{tab:notation}
  \centering
  \footnotesize
  \begin{tabular}{lll}
    \hline\hline
    Symbol & Meaning & Defined in \\
    \hline
    \multicolumn{3}{l}{\textit{Data and lens model}} \\
    $\lambda$ & Lens and cosmological parameters (all parameters except the source positions; $L$ in \PaperI) & Sect.~\ref{sec:families} \\
    $P(\lambda)$ & Prior on $\lambda$ & \\
    $k = 1, \dots, K$ & Index of a family of multiple images (one point-like source each); $K$ families & Sect.~\ref{sec:families} \\
    $i = 1, \dots, I_k$ & Index of the observed images of family $k$ (I) & Sect.~\ref{sec:families} \\
    $P_k$ & Number of predicted images of source $k$ & Sect.~\ref{sec:families} \\
    $z_k$ & Redshift of source $k$ & \\
    $\hat\theta_{ki}$, $\theta_{ki}$ & Observed and predicted (true) position of image $i$ of family $k$ (I) & Eq.~\eqref{eq:generative} \\
    $\Prec_{ki}$ & Precision matrix ($2\times2$) of $\hat\theta_{ki}$ (I) & Eq.~\eqref{eq:generative} \\
    $\sigma$ & Position error for isotropic errors, $\Prec_{ki} = \sigma^{-2} I_2$ & \\
    $D_k$, $D$ & Data of family $k$, $\{\hat\theta_{ki}\}_{i=1}^{I_k}$, and of all families & Sect.~\ref{sec:families} \\
    $\hat\theta_k$, $\Prec_k$ & Stacked $2I_k$-vector of the images of family $k$, and its block-diagonal precision & Sect.~\ref{sec:families} \\
    $\beta_k$ & Unknown position of source $k$ & \\
    $f_k$ & Lens mapping to the plane of source $k$, $\beta = f_k(\theta) \equiv f(\theta; \lambda, z_k)$ (I) & Sect.~\ref{sec:families} \\
    $A_k(\theta)$, $\mu$ & Jacobian matrix of $f_k$ (I); signed magnification $\mu = 1/\det A$ & Sect.~\ref{sec:families} \\
    $\hat\beta_{ki}$, $\hat A_{ki}$ & $f_k$ and its Jacobian at the observed image $\hat\theta_{ki}$ & Sect.~\ref{sec:families} \\
    $A_{ki}$, $\mu_{ki}$ & Jacobian and magnification at the predicted image $\theta_{ki}$ & \\
    $\theta_\mathrm{E}$ & Einstein radius; for a cluster, $(\mathcal{A}/\pi)^{1/2}$, with $\mathcal{A}$ the area within the tangential critical curve at $z \simeq 1.8$ & Sect.~\ref{sec:mock_setup} \\
    \multicolumn{3}{l}{\textit{Linearized family}} \\
    $B_{ki}$, $B_k$ & Source-plane precision of image $i$ and of family $k$ (I, Eqs.~48--49) & Eq.~\eqref{eq:Bk} \\
    $\bar\beta_k$, $\chi^2_k$ & Best source position (I) and minimum $\chi^2$ of family $k$ & Eq.~\eqref{eq:Bk} \\
    $X_k$ & $2I_k \times 2$ design matrix stacking the $\hat A_{ki}^{-1}$ & Sect.~\ref{sec:contrast} \\
    $C_k$ & Normalization of the image-plane density, $\prod_i |\Prec_{ki}/2\pi|^{1/2}$ & Eq.~\eqref{eq:L_SP} \\
    $\epsSP$ & Diagnostic of the source-plane linearization of a family & Sect.~\ref{sec:epssp} \\
    \multicolumn{3}{l}{\textit{Treatments of the source position}} \\
    $\Like_k(\lambda)$ & Likelihood of family $k$ after the treatment of $\beta_k$; superscripts below & Sect.~\ref{sec:treatments} \\
    $\LP_k$, $\LG_k$ & Profile likelihood; marginal with the Gaussian prior of \PaperI\ (default) & Eqs.~\eqref{eq:LP}, \eqref{eq:LG} \\
    $\LS_k$, $\LJ_k$, $\LC_k$ & Selection-conditioned (exact), Jeffreys, and contrast likelihoods & Sects.~\ref{sec:selection}, \ref{sec:contrast} \\
    $\hat\beta_{k0}$, $B_{k0}$ & Mean and precision of the Gaussian source prior of \PaperI\ (I) & Sect.~\ref{sec:treatments} \\
    $\Sel_k(\lambda)$, $|\Sel_k(\lambda)|$ & Selected source region (sources multiply imaged and observable) and its area & Sect.~\ref{sec:selection} \\
    $\Reg_k(\lambda)$, $|\Reg_k(\lambda)|$ & Image-plane region covered by the images of the sources in $\Sel_k$, and its area & Sect.~\ref{sec:selection} \\
    $p_{\Sel,k}(\lambda)$ & Posterior probability that source $k$ lies in $\Sel_k(\lambda)$ & Sect.~\ref{sec:selection} \\
    $\Field$ & Observable image-plane field, minus the masks & Sect.~\ref{sec:selection} \\
    $Z_k(\lambda)$, $\tilde\Prec$ & Normalization of the Jeffreys prior, computed with a nominal image precision $\tilde\Prec$ & Sect.~\ref{sec:selection} \\
    $a$ & Magnification-bias exponent, $N(>F) \propto F^{-a}$ & Sect.~\ref{sec:selection} \\
    $y_k$ & Whitened residuals of family $k$, $\Prec_k^{1/2}(\hat\theta_k - t_k)$ & Sect.~\ref{sec:contrast} \\
    $u_k$, $v_k$ & Whitened contrasts ($2I_k - 2$) and source-direction component ($2$) of family $k$ & Sect.~\ref{sec:contrast} \\
    $\Prec_{\mathrm{ref},k}$, $B_{\mathrm{ref},k}$ & Reference precision used for whitening, and its source-plane image & Sect.~\ref{sec:contrast} \\
    $s$, $\Sigma_k(s)$ & Free noise (or systematic-error) scale, and the covariance of the images of family $k$ & Sect.~\ref{sec:contrast_noise} \\
    $E^\mathrm{C}$ & Evidence with the contrast likelihood & Sect.~\ref{sec:contrast_evidence} \\
    $w_k$, $V_k$ & Image-plane weight; area of the fixed region on which $\beta_k$ is sampled & Eq.~\eqref{eq:weight_ip}, Sect.~\ref{sec:contrast_recipes} \\
    $\ksheet$ & Convergence of a mass-sheet transformation, $f \to (1-\ksheet) f$ & Sect.~\ref{sec:hidden} \\
    \multicolumn{3}{l}{\textit{Mock lens models}} \\
    $\sigma_{\mathrm{v},1}$, $r_{\mathrm{c},1}$, $\varepsilon_1$, $\theta_1$, $(x_1, y_1)$ & Velocity dispersion, core radius, ellipticity, position angle, and center of the main halo & Sect.~\ref{sec:mocks} \\
    $\sigma_{\mathrm{v},2}$, $r_{\mathrm{c},2}$, \dots & The same for the second halo & Sect.~\ref{sec:mocks} \\
    $\sigma_\mathrm{v,r}$, $a_\mathrm{r}$ & Reference velocity dispersion and cut radius of the members & Sect.~\ref{sec:mocks} \\
    \multicolumn{3}{l}{\textit{Test metrics}} \\
    $h$, $z$ & Posterior half-width $(q_{84} - q_{16})/2$; $z = (\text{median} - \text{truth})/h$ & Sect.~\ref{sec:toys} \\
    $\langle z \rangle$, $C_{68}$ & Mean of $z$ over realizations; fraction of 68\% intervals containing the truth & Sect.~\ref{sec:toys} \\
    \hline
  \end{tabular}
  \tablefoot{For a positive-definite matrix $M$, $|M|$ denotes its determinant, as in \PaperI; the determinant of a Jacobian is written $\det A$. $I_2$ is the $2\times2$ identity matrix. ``(I)'' marks the symbols of \PaperI; equation numbers prefixed by ``I'' refer to \PaperI.}
\end{table*}


\section{Jeffreys normalization and magnification bias}
\label{app:jeffreys}

\paragraph{Image-plane form of $Z_k$.} The model images of a source at
$\beta$, $\theta_{kp}(\beta)$ with $p = 1, \dots, P_k(\beta)$, define
$B_k(\beta; \lambda) = \sum_p A_{kp}^{-\T} \tilde\Prec A_{kp}^{-1}$, with
$A_{kp}$ the Jacobian at $\theta_{kp}$. The images of all the sources in
$\Sel_k$ cover a region $\Reg_k(\lambda)$ of the image plane. Splitting the
integrand of Eq.~\eqref{eq:LJ} among the images of each source with weights
$|\mu_p| / \sum_{p'} |\mu_{p'}|$, and changing variables from $\beta$ to
$\theta_p$ with $\dd^2\beta = |\mu_p|^{-1} \dd^2\theta$, gives
\begin{equation}
  Z_k(\lambda) = \int_{\Reg_k(\lambda)} \frac{|B_k(f_k(\theta);
  \lambda)|^{1/2}}{\sum_{p} |\mu_p(f_k(\theta))|} \, \dd^2\theta
  \simeq \bar\gamma \, |\tilde\Prec|^{1/2} \, |\Reg_k(\lambda)| .
  \label{eq:Z_image}
\end{equation}
The integrand is bounded, since numerator and denominator diverge together at
the critical curves; a direct quadrature in the source plane, where the
integrand is singular at the caustics, does not converge. For one image,
$|B_{kp}|^{1/2} = |\mu_p| |\tilde\Prec|^{1/2}$, and the Minkowski determinant
inequality, $|\sum_p B_{kp}|^{1/2} \ge \sum_p |B_{kp}|^{1/2}$ for $2\times2$
positive-definite matrices, shows that the integrand is $|\tilde\Prec|^{1/2}
\gamma(\theta)$ with $\gamma \ge 1$, with equality when one image dominates
or when the $B_{kp}$ are proportional. When $\gamma$ varies slowly, with
mean $\bar\gamma$, $Z_k$ is proportional to the area $|\Reg_k|$, which
requires only the lens mapping of a set of image-plane points. Over the
prior range of the toys of Sect.~\ref{sec:toys}, the area reproduces 87\%
(toy A) and 58--77\% (toy B) of the variation of $\log Z_k$, and near the
posterior its effect on the inference is indistinguishable from that of the
exact $Z_k$.

\paragraph{Magnification bias.} For sources uniform on the sky with
cumulative counts $N(>F) \propto F^{-a}$, the prior conditioned on a
flux-limited selection is
\begin{equation}
  P_a(\beta_k \mid \lambda) = \frac{\Ind_{\Sel_k(\lambda)}(\beta_k) \,
  |\mu_\mathrm{obs}(\beta_k)|^a}{N_{a,k}(\lambda)} ,
  \qquad
  N_{a,k} = \int_{\Sel_k} |\mu_\mathrm{obs}|^a \, \dd^2\beta ,
  \label{eq:prior_magbias}
\end{equation}
and Eq.~\eqref{eq:laplace} gives $\Like_k \simeq \LP_k \, 2\pi|B_k|^{-1/2}
|\mu_\mathrm{obs}(\bar\beta_k)|^a p_{\Sel,k} / N_{a,k}$. A family is
identified only if at least two of its images are detected, so
$\mu_\mathrm{obs}$ is the magnification of the second-brightest observable
image; the brightest gives an upper limit to the effect. The exponent
depends on how the family was found: for unresolved sources selected by
flux, such as faint line emitters, $a = -(1 + \alpha_\mathrm{S}) \approx
0.5$--$1$ for a faint-end slope $\alpha_\mathrm{S} \approx -1.5$ to $-2$ of
the luminosity function; for resolved sources detected against a uniform
background the effective exponent is about $a/2$, since the signal-to-noise
ratio scales as $|\mu|^{1/2}$; for sources selected by surface brightness,
which lensing conserves, $a \simeq 0$. With $a = 1$, $N_{1,k}$ is the
image-plane area covered by the limiting images of the selected sources, and
the likelihood has the form of Eq.~\eqref{eq:LJ} with the area normalization
of Eq.~\eqref{eq:Z_image}: a flux-limited selection with $a = 1$ is an
approximate physical justification of the Jeffreys prior. The two differ in
which images enter, all model images (hidden ones included) for the
Jeffreys prior and only the limiting observable one for the selection.


\section{Selected regions and selection references}
\label{app:selection_area}

For a single lens plane, the deflection is computed once per parameter
vector on an image-plane grid, and rescaled by the distance ratio of each
source redshift. Each grid cell is split into two triangles, and the
piecewise-linear lens mapping is rasterized on a source-plane pixel grid. For
each pixel this gives the number of images, the number of unobservable ones
(outside $\Field$ or within a mask), and the magnifications of the two
brightest observable images; from these follow $\Sel_k$, $|\Sel_k|$,
$N_{a,k}$, the exact $Z_k$, and $|\Reg_k|$. On RXJ2248, with a $0.25''$
grid, halving the step changes $\sum_k \log|\Sel_k|$ by 0.1 and the
magnification-weighted sums by at most 0.3, at a cost of about 0.6~s per
parameter vector on 8 threads. The areas are robust on coarse grids: with a
$5''$ step and a small raster per family, $\sum_k \log|\Sel_k|$ correlates at
0.995 with the fine-grid values, adds negligible roughness to the
log-likelihood, and costs about 2.6~ms on one thread, 10--12 times the
contrast likelihood in the mock fits. The magnification-weighted quantities
are not reproduced at any coarse step.

\paragraph{Selection references for RXJ2248.} For the comparison of
Sect.~\ref{sec:realdata}, the selection region of each family requires at
least two observable images in the field of the catalog (with a $10''$
margin), outside masks of $0.5''$ around the 222 members and $3''$ around the
brightest cluster galaxy, with the magnification bias of
Sect.~\ref{sec:magbias} for $a = 0$ and $a = 1$, applied in the latter
case to the second-brightest ($\mu^{(2)}$) or the brightest ($\mu^{(1)}$)
observable image. The four families with $\epsSP \ge 0.15$ are analyzed in the image
plane, and the cosmology is fixed. The references are obtained by
reweighting posterior samples of the default with the ratio of the family
likelihoods. Table~\ref{tab:rxj2248} gives the shifts. With masks of $0''$
or $1''$ and field margins of $5''$ or $20''$, they change by at most 0.15
standard deviations.

\begin{table}
  \caption{RXJ2248: shifts of the default and of the contrast likelihood
  from selection-conditioned references, in reference standard deviations.}
  \label{tab:rxj2248}
  \centering
  \begin{tabular}{llrrr}
    \hline\hline
    Reference & Likelihood & $r_{\mathrm{c},1}$ & $\varepsilon_1$ & $\sigma_{\mathrm{v},1}$ \\
    \hline
    $a = 0$ & default & $-0.30$ & $+0.43$ & $-0.41$ \\
            & contrast & $+0.22$ & $-0.32$ & $+0.09$ \\
    $\mu^{(2)}$, $a = 1$ & default & $-0.36$ & $+0.49$ & $-0.42$ \\
            & contrast & $+0.13$ & $-0.18$ & $+0.03$ \\
    $\mu^{(1)}$, $a = 1$ & default & $-0.57$ & $+0.74$ & $-0.58$ \\
            & contrast & $-0.08$ & $+0.02$ & $-0.12$ \\
    \hline
  \end{tabular}
  \tablefoot{$r_{\mathrm{c},1}$, $\varepsilon_1$, and $\sigma_{\mathrm{v},1}$ are the core radius,
  ellipticity, and velocity dispersion of the main halo. Flagged families in
  the image plane, fixed cosmology; bootstrap errors 0.01--0.08.}
\end{table}


\section{Derivation of the contrast likelihood}
\label{app:derivations}

We drop the family index. Within the linearization, the $2I$ stacked image
positions are $\hat\theta = t + X\beta + \epsilon$, with $X$ the $2I \times
2$ design matrix of full rank and $\epsilon \sim \Normal(0, \Sigma)$. Let
$\Prec_\mathrm{ref}$ be a fixed reference precision, $y =
\Prec_\mathrm{ref}^{1/2} (\hat\theta - t)$, $W = \Prec_\mathrm{ref}^{1/2} X$,
and $S = \Prec_\mathrm{ref}^{1/2} \Sigma \Prec_\mathrm{ref}^{1/2}$, so that $y
= W\beta + \epsilon'$ with $\epsilon' \sim \Normal(0, S)$. Let $Q$ be a $2I
\times (2I - 2)$ matrix with orthonormal columns and $Q^\T W = 0$, and $V =
W (W^\T W)^{-1/2}$, so that $U = [Q, V]$ is orthogonal. The contrasts $u =
Q^\T y$ do not depend on $\beta$ and are distributed as $\Normal(0, Q^\T S
Q)$, so that
\begin{equation}
  \LC = (2\pi)^{-(I - 1)} \, |Q^\T S Q|^{-1/2}
  \exp\Bigl[-\tfrac{1}{2} u^\T (Q^\T S Q)^{-1} u\Bigr] .
  \label{eq:LC_general}
\end{equation}
It depends on $Q$ only through its column space, as the identities below
show.

\paragraph{Determinant.} Since $U$ is orthogonal, $|U^\T S U| = |S|$. The
block $Q^\T S Q$ of $M = U^\T S U$ and the block $V^\T S^{-1} V$ of $M^{-1}
= U^\T S^{-1} U$ are related by the block-inverse formula, $|M| = |Q^\T S Q|
/ |V^\T S^{-1} V|$. With $|V^\T S^{-1} V| = |W^\T S^{-1} W| / |W^\T W|$,
\begin{equation}
  |Q^\T S Q| = \frac{|S| \, |W^\T S^{-1} W|}{|W^\T W|} .
  \label{eq:det_identity}
\end{equation}

\paragraph{Quadratic form.} Let $R = S^{-1} - S^{-1} W (W^\T S^{-1} W)^{-1}
W^\T S^{-1}$. Both $R$ and $Q (Q^\T S Q)^{-1} Q^\T$ vanish on the columns of
$W$ and map $SQ$ to $Q$. The columns of $W$ and of $SQ$ form a basis: if $Wa
+ SQb = 0$, multiplying by $Q^\T$ gives $Q^\T S Q b = 0$, hence $b = 0$ and
$a = 0$. The two matrices therefore coincide, and
\begin{equation}
  u^\T (Q^\T S Q)^{-1} u = y^\T R y = \min_\beta \, (y - W\beta)^\T S^{-1}
  (y - W\beta) = \chi^2(\lambda, s) ,
  \label{eq:quad_identity}
\end{equation}
where the last expression is the generalized least-squares $\chi^2$ of the
family, $\min_\beta (\hat\theta - t - X\beta)^\T \Sigma^{-1} (\hat\theta - t
- X\beta)$.

\paragraph{Closed form.} With $|S| = |\Prec_\mathrm{ref}| \, |\Sigma|$,
$W^\T S^{-1} W = X^\T \Sigma^{-1} X = B(\lambda, s)$, and $W^\T W = X^\T
\Prec_\mathrm{ref} X = B_\mathrm{ref}$, Eqs.~\eqref{eq:LC_general}--\eqref{eq:quad_identity}
give
\begin{equation}
  \LC = (2\pi)^{-(I-1)} \, |\Sigma|^{-1/2} \, \mathrm{e}^{-\chi^2/2} \,
  \left[ \frac{|B_\mathrm{ref}|}{|\Prec_\mathrm{ref}| \, |B|} \right]^{1/2} ,
\end{equation}
which is Eq.~\eqref{eq:LC_noise}, since the profile likelihood with
covariance $\Sigma$ is $\LP = (2\pi)^{-I} |\Sigma|^{-1/2}
\mathrm{e}^{-\chi^2/2}$. For $\Sigma = \Prec^{-1}$ and $\Prec_\mathrm{ref} =
\Prec$ we have $B = B_\mathrm{ref}$, and Eq.~\eqref{eq:LC} follows.

\paragraph{Factorization and implicit prior.} For fixed errors take
$\Prec_\mathrm{ref} = \Prec$, so that $S = I$. Then $(u, v) = U^\T y$, with
$v = V^\T y = B^{1/2} \beta + \tilde\epsilon$, and $u$ and $\tilde\epsilon
\sim \Normal(0, I_2)$ are independent. Since $U$ is orthogonal and $y$
differs from $\hat\theta$ by a translation and a fixed linear map,
\begin{equation}
  P(D \mid \lambda) \propto \LC(\lambda) \int \Normal\bigl(v; B^{1/2}\beta,
  I_2\bigr) \, P(\beta \mid \lambda) \, \dd^2\beta ,
\end{equation}
with a constant independent of $\lambda$, which is
Eq.~\eqref{eq:factorization}. With $\xi = B^{1/2}\beta$, the integral is
the convolution of a unit Gaussian with the prior density of $\xi$. It is
independent of $\lambda$ if and only if this density is, because the
Fourier transform of the Gaussian never vanishes. The flat density, the
only choice that adds no information on the source population, gives
$P(\beta \mid \lambda) \propto |B|^{1/2}$, Eq.~\eqref{eq:implicit_prior}.

\paragraph{The image-plane weight.} In the image plane, the likelihood
$P(D \mid \lambda, \beta)$ has its maximum $\LP(\lambda)$ at $\beta_*$
and, in the Gauss--Newton approximation, Hessian $\sum_i A_i^{-\T}
\Sigma_i^{-1} A_i^{-1} \simeq B$, with the Jacobians at the predicted images
equal to those at the observed ones to within the errors. Laplace's method
then gives
\begin{equation}
  \int P(D \mid \lambda, \beta) \, w(\beta; \lambda) \, \dd^2\beta \simeq
  \LP(\lambda) \, 2\pi \, \frac{|B_\mathrm{ref}(\beta_*; \lambda)|^{1/2}}
  {|B(\lambda, s)|^{1/2}} ,
\end{equation}
which is Eq.~\eqref{eq:LC_noise} times $|\Prec_\mathrm{ref}|^{1/2}$, a
constant, and Eq.~\eqref{eq:LC} times $|\Prec|^{1/2}$ for fixed errors.


\section{Toy models}
\label{app:toys}

\subsection{Lensing toys}
\label{app:toy_models}

\paragraph{Toy A: circular power law, one source plane.} The convergence
scales as $\theta^{1-\gamma}$, so that the deflection is $\alpha(\theta) =
\theta_\mathrm{E} (\theta/\theta_\mathrm{E})^{2-\gamma} e_\theta$, with $e_\theta$ the unit vector along $\theta$,
$\lambda = (\theta_\mathrm{E}, \gamma)$ and a flat prior on $[0.7, 1.3]
\times [1.4, 1.98]$. Sources are uniform within the radial caustic, of
radius $\beta_\mathrm{c} = \theta_\mathrm{E} (\gamma - 1) (2 -
\gamma)^{(2-\gamma)/(\gamma-1)}$, and the two outer images are observed. The
selected region is the disk of radius $\beta_\mathrm{c}$, and the exact
Jeffreys normalization is a one-dimensional integral, computed by Gaussian
quadrature to a relative accuracy of $10^{-11}$.

\paragraph{Toy B: isothermal sphere, sheet, and shear, two source planes.}
The lens equation is $\beta = M\theta - d\,\theta_\mathrm{E} e_\theta$,
with $M = (1 - d\ksheet) I_2 - d\,\Gamma$, where $\Gamma$ is a fixed external
shear with components $(0.15, 0.08)$ and the distance ratio $d$ alternates
between 1 and 0.65 among the sources. The free parameters are $\lambda =
(\theta_\mathrm{E}, \ksheet)$, with a flat prior on $[0.7, 1.3] \times
[-0.4, 0.4]$. For each source plane $\ksheet$ is an exact mass-sheet
direction, partly broken by the two planes and by the shear. A family is
selected if all its images lie at $|\theta| > 0.3\,\theta_\mathrm{E}$,
outside the lens galaxy; the selected region is then an ellipse with
analytic area. The systems are mostly doubles, with about 10\% quads. The
exact Jeffreys normalization is computed with the image-plane
form~\eqref{eq:Z_image}, to about 1\%: a direct quadrature in the source
plane did not converge, because of the singularities of the integrand at the
caustics.

\paragraph{Protocol.} For each configuration $(\sigma, K)$ we generate 500
realizations, each with $K$ sources drawn uniformly in $\Sel_k(\lambda)$,
all their selected images, and Gaussian noise $\sigma$. The posterior of
$\lambda$ is computed on an $81 \times 81$ grid, refined in four zoom passes.
For each parameter with posterior median $m$ and quantiles $q_{16}$ and
$q_{84}$, we compute the half-width $h = (q_{84} - q_{16})/2$ and the
standardized error $z = (m - \lambda_\mathrm{true}) / h$. Over the
realizations, we report the mean $\langle z \rangle$ and the coverage
$C_{68}$, the fraction of realizations whose 16--84\% interval contains the
truth. We use two modes: a fixed truth ($\theta_\mathrm{E} = 1$, and $\gamma =
1.8$ or $\ksheet = 0.1$), a frequentist check; and simulation-based
calibration \citep[SBC;][]{Talts2018}, with the truth drawn from the prior
for each realization, in which the exact posterior has nominal coverage for
any amount of data. The Monte Carlo errors are about $0.045$ times the rms
of $z$ on $\langle z \rangle$, and $0.021$ on $C_{68}$.

\subsection{The linear model}
\label{sec:linear_toy}

In lensing $X_k$ depends on $\beta_k$, and the contrasts are independent of
the source only to first order. To separate this effect from the
construction, we use a model in which each family has two images that are
exact affine functions of the source, $\theta_{ki} = M_i(\lambda) \beta_k +
t_i(\lambda)$, with $\lambda = (p, q)$, a flat prior on $[0.6, 1.4]^2$, and
\begin{align}
  M_1 & {} = \begin{pmatrix} 1/p & 0.2 \\ 0 & 1.5 \end{pmatrix} , &
  t_1 & {} = \begin{pmatrix} q \\ 0 \end{pmatrix} , \notag\\
  M_2 & {} = \begin{pmatrix} -0.8 & 0 \\ 0.3q & 1/(pq) \end{pmatrix} , &
  t_2 & {} = \begin{pmatrix} -q \\ 0.4 \end{pmatrix} .
  \label{eq:linear_toy}
\end{align}
Here the whitened contrasts are exactly independent of the source
distribution. We draw the sources from two populations whose scale
$R(\lambda) = 0.4\,p^2/q$ depends on the lens model: uniform in the disk
$|\beta| < R$, or Gaussian with variance $R^2$, for which the exact
posterior is available analytically. The errors are equal ($\sigma$ for
both images) or unequal ($\sigma$ and $2\sigma$).

\begin{table*}
  \caption{Linear model: mean standardized error $\langle z \rangle$ of $p$
  (of $q$ in parentheses), SBC.}
  \label{tab:linear_toy}
  \centering
  \begin{tabular}{lcccc}
    \hline\hline
    Setting & Default & Contrast & Harville & Exact \\
    \hline
    disk, equal, $0.05$, 30 & $+1.14$ ($-0.29$) & $-0.12$ ($-0.06$) & $=$ contrast & -- \\
    gauss, equal, $0.05$, 30 & $+0.61$ ($-0.30$) & $-0.08$ ($-0.11$) & $=$ contrast & $-0.13$ ($-0.07$) \\
    disk, unequal, $0.05$, 30 & $+2.49$ ($-0.65$) & $-0.04$ ($-0.06$) & $+0.21$ ($-0.35$) & -- \\
    disk, unequal, $0.1$, 100 & $+14.6$ ($-1.31$) & $+0.02$ ($-0.07$) & $+1.58$ ($-1.49$) & -- \\
    gauss, unequal, $0.05$, 100 & $+2.35$ ($-1.17$) & $-0.02$ ($-0.10$) & $+0.29$ ($-0.53$) & $-0.04$ ($-0.10$) \\
    gauss, unequal, $0.1$, 100 & $+5.24$ ($-2.42$) & $+0.01$ ($-0.10$) & $+0.71$ ($-1.03$) & $-0.05$ ($-0.09$) \\
    \hline
  \end{tabular}
  \tablefoot{The setting lists the source population, the errors, $\sigma$,
  and $K$. The first two rows use 500 realizations, the others 1000.}
\end{table*}

Table~\ref{tab:linear_toy} shows the results. The contrast likelihood is
calibrated in all 24 configurations we tested, for both populations and both
error settings: $|\langle z \rangle| \le 0.17$, rms of $z$ between $0.97$
and $1.15$, and $C_{68} = 0.63$--$0.73$; it is indistinguishable from the
exact posterior. The default is biased by up to 14.6 half-widths. The
Harville form of REML coincides with the contrast likelihood for equal
errors, but with unequal errors it is biased by up to 1.6 half-widths, in the
same direction as the default: the whitening of Sect.~\ref{sec:contrast_construction} is
essential. The small offsets of about $-0.1$, shared by all calibrated
variants including the exact posterior, come from the bounded prior box:
SBC guarantees the coverage, but not $\langle z \rangle = 0$ for $z$
normalized by the interval width.

The same model, with a free deflection systematic $s$
(Sect.~\ref{sec:contrast_noise}) and catalog errors $0.02$ and $0.04$, shows
that Eq.~\eqref{eq:LC_noise} is calibrated for $p$, $q$, and $s$ ($C_{68} =
0.61$--$0.71$ for $K = 10$ and 30), while the profile likelihood
underestimates $s$ by twelve half-widths at $K = 10$ and collapses onto $s = 0$
at $K = 30$. When the systematic dominates ($\sigma = 0.05$--$0.1$, $s$ up
to $0.2$) and $K = 100$, the contrast likelihood with the catalog
reference is biased by $+0.64$ half-widths on $q$, and by $+0.24$ with a
reference that includes a fiducial systematic, against $+0.02$ for the
exact posterior. Finally, the anchor prior of Sect.~\ref{sec:contrast_ip}
behaves like the contrast likelihood when the most magnified image is the
anchor, and is worse with the least magnified one.


\section{The contrast likelihood in the image-plane analysis}
\label{app:imageplane}

\paragraph{The wall.} The logarithm of the weight~\eqref{eq:weight_ip} grows as $\log|\mu|$
toward the caustic, where the matched images lie on a critical curve.
When the lens equation is solved locally, starting from the observed
images, a source just outside the caustic has no solution near some observed
image. If the solver then returns an approximate image (for example the
point of closest approach, with a penalty that vanishes at the caustic),
that prediction stays on the critical curve, the weight stays at its maximum
while the penalty grows from zero, and the posterior leaks beyond the
caustic: 33--44\% of the samples on RXJ2248, with shifts of up to 1.6
posterior half-widths. The wall sets the log-density to $-\infty$ whenever a
predicted image is not a real solution of the lens equation. With it, local
solutions agree with a global search of the images on an adaptive grid within
0.05--0.19 half-widths.

\paragraph{The determinant floor.} In the weight, we replace $|\det A_{ki}|$
by $\bigl[(\det A_{ki})^2 + \sigma_{ki}^2 |\nabla \det A_{ki}|^2\bigr]^{1/2}$,
with $\sigma_{ki}^2$ half the trace of the covariance of image $i$ and
$\nabla \det A_{ki}$ the image-plane gradient. Without it, when a critical
curve crosses an observed image, the weight of that family jumps by 5--7 in
log within about 0.05 posterior half-widths, and the chains do not
converge ($\hat R$ up to 2.2 on test mocks); with it, the largest change of
the weight along slices through the truth drops from 50--136 to at most 2.3
per half-width, and the same mocks converge ($\hat R \le 1.05$), at about 10\%
extra cost.

\paragraph{Mixing.} With wall and floor, the posterior presses against a
sharp, $\lambda$-dependent edge in the space of the source positions. This
slows down the mixing of the chains at large $\sigma$ and $K$, without
trapping them: longer chains converge.

\paragraph{The image-plane anchor prior.} For each family analyzed in
the image plane, the sampled coordinates are those of one image, the
anchor $\theta_a$, drawn uniformly in a fixed cell around the observed
anchor image (a disk of $2''$ intersected with its Voronoi cell among the
images of the family), and the source is $\beta_k = f_k(\theta_a)$. The
implied prior, $|\mu_a| \Ind[\theta_a \in \text{cell}] / |\text{cell}|$, is
proper, and its normalization does not depend on $\lambda$. In the Laplace
approximation its log-weight relative to Eq.~\eqref{eq:LC} is $\frac{1}{2}
\log|B_{ka}| - \frac{1}{2} \log|B_k|$, with $B_{ka}$ the precision of the
anchor alone: mass-sheet invariant, and constant when one image dominates.
With the most magnified image as anchor, it agrees with the contrast
likelihood on RXJ2248 (largest shift 0.13 half-widths) and on 30 mocks (mean
paired shifts $\le 0.17$ half-widths), mixes better (90th percentile of the
largest $\hat R$ 1.06 against 1.25, with chains shorter than those of
Sect.~\ref{sec:mocks}), and costs 1.6 times as much. In the
toys it brings no gain in bias.


\section{Mock clusters: generation and checks}
\label{app:mocks}

\begin{figure}
  \centering
  \includegraphics[width=\hsize]{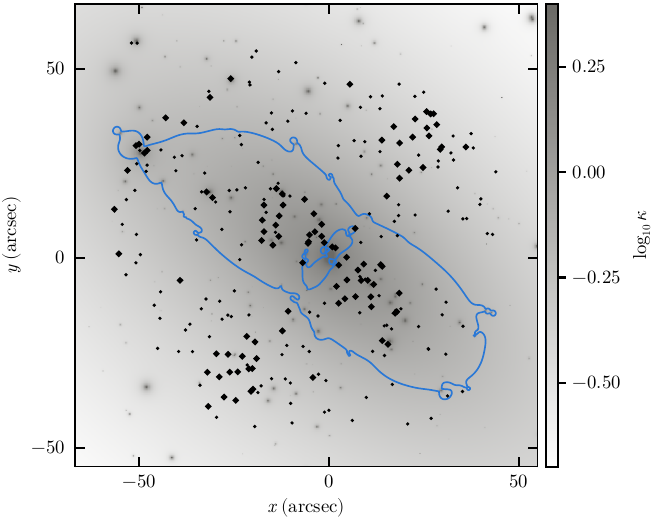}
  \caption{The truth of the mock clusters: convergence of the RXJ2248 model
  for $z_\mathrm{s} = 2$ (gray, logarithmic scale) and its critical curves
  (blue; the small loops around single members are omitted), with the
  noise-free images of one mock with $K = 80$: diamonds for the
  families with four or more images, dots for the others.}
  \label{fig:mock_truth}
\end{figure}

Figure~\ref{fig:mock_truth} shows the truth and one mock catalog. For each
source redshift, the selected region of the source plane is
computed on a $0.25''$ raster (Appendix~\ref{app:selection_area}), and the
sources are drawn uniformly in it. The images are found by solving the lens
equation on a $0.25''$ grid; only the observable images are kept, and
Gaussian noise is added. Each mock is generated from its own seed and is
reproduced bit for bit by an independent single-thread run (tested on three
mocks per configuration). Checks on the 100 mocks (5200 families, 3.2 images
each on average): the noise-free images satisfy the lens equation to $7
\times 10^{-7}{}''$; every image is observable; the noise has mean $+0.001$,
standard deviation $0.996$, and excess kurtosis $+0.03$ over 33\,462
coordinates; and the source positions are uniform in the selected regions
(Kolmogorov--Smirnov statistics $\sqrt{n} D = 0.94$ and $0.89$ in the two
coordinates, against 1.36 at 95\%).

\paragraph{The second truth.}
The synthetic cluster of Sect.~\ref{sec:syn1} has two cored isothermal
elliptical halos with core radii $r_{\mathrm{c},1}$, $r_{\mathrm{c},2}$, ellipticities
$\varepsilon_1$, $\varepsilon_2$, position angles $\theta_1$, $\theta_2$,
velocity dispersions $\sigma_{\mathrm{v},1}$, $\sigma_{\mathrm{v},2}$, and centers $(x_1, y_1)$,
$(x_2, y_2)$; an external shear $(\gamma_1, \gamma_2)$; and 150 members,
truncated isothermal spheres on the scaling relations of the RXJ2248 model,
with reference velocity dispersion $\sigma_\mathrm{v,r}$ and cut radius
$a_\mathrm{r}$. The members follow two elliptical distributions around the
halos, each with a brightest galaxy at its center, and magnitudes from a
Schechter function. The lens is at $z = 0.45$, the cosmology is fixed
($\Omega_\mathrm{m} = 0.3$, $h_0 = 0.7$, flat), and the 20 source redshifts
are drawn once, uniformly in 1--6. The field is $150'' \times 130''$; the
masks and the magnification cut are those of the RXJ2248 mocks. The families
have 3.5 images on average; at $\sigma = 0.48''$, on average 9 of the 40
families per mock (range 4--15) have $\epsSP \ge 0.15$. The mocks pass the same checks: they are
reproduced bit for bit; the noise-free images satisfy the lens equation to
$10^{-6}{}''$; the noise has mean $+0.004$ and standard deviation $0.992$
over 5556 coordinates at $\sigma = 0.48''$ (and $0.979$ over 5624 at
$0.20''$); and the sources are uniform in the selected regions ($\sqrt{n} D
= 1.09$ and $1.26$). Table~\ref{tab:syn1} gives the results for all
parameters.

\begin{table*}
  \caption{Second truth, $K = 40$, $\sigma = 0.48''$: mean standardized
  error $\langle z \rangle$ over 20 mocks, and paired shifts from the exact
  selection model over eight of them, in half-widths. Standard errors are
  0.15--0.26 for $\langle z \rangle$ and 0.02--0.08 for the shifts. The
  priors are uniform and contain the truth.}
  \label{tab:syn1}
  \centering
  \begin{tabular}{lrrrrr}
    \hline\hline
    Parameter & Truth & \multicolumn{2}{c}{$\langle z \rangle$} &
      \multicolumn{2}{c}{Shift from selection} \\
     & & default & contrast & default & contrast \\
    \hline
    $r_{\mathrm{c},1}$ ($''$) & 8 & $-0.45$ & $+0.13$ & $-0.63$ & $-0.07$ \\
    $\varepsilon_1$ & 0.45 & $+0.69$ & $+0.25$ & $+0.48$ & $+0.05$ \\
    $\theta_1$ ($^\circ$) & 25 & $+0.24$ & $+0.24$ & $+0.01$ & $-0.03$ \\
    $\sigma_{\mathrm{v},1}$ (km\,s$^{-1}$) & 900 & $-0.28$ & $+0.05$ & $-0.37$ & $-0.02$ \\
    $x_1$ ($''$) & 0 & $-0.54$ & $-0.30$ & $-0.27$ & $-0.01$ \\
    $y_1$ ($''$) & 0 & $+0.32$ & $+0.06$ & $+0.30$ & $+0.06$ \\
    $r_{\mathrm{c},2}$ ($''$) & 12 & $-0.17$ & $+0.06$ & $-0.16$ & $+0.00$ \\
    $\varepsilon_2$ & 0.35 & $+0.23$ & $-0.10$ & $+0.37$ & $+0.12$ \\
    $\theta_2$ ($^\circ$) & $-55$ & $+0.13$ & $-0.03$ & $+0.18$ & $+0.05$ \\
    $\sigma_{\mathrm{v},2}$ (km\,s$^{-1}$) & 780 & $-0.35$ & $-0.10$ & $-0.22$ & $-0.01$ \\
    $x_2$ ($''$) & $-40$ & $+0.33$ & $+0.20$ & $+0.01$ & $-0.08$ \\
    $y_2$ ($''$) & 22 & $-0.25$ & $-0.20$ & $+0.06$ & $+0.07$ \\
    $\gamma_1$ & 0.04 & $-0.06$ & $-0.03$ & $-0.06$ & $+0.00$ \\
    $\gamma_2$ & $-0.03$ & $+0.31$ & $+0.30$ & $-0.01$ & $-0.03$ \\
    $\sigma_\mathrm{v,r}$ (km\,s$^{-1}$) & 230 & $-0.06$ & $+0.11$ & $-0.23$ & $-0.01$ \\
    $a_\mathrm{r}$ ($''$) & 9 & $+0.33$ & $+0.04$ & $+0.39$ & $+0.03$ \\
    \hline
    Joint test, $p$ & & 0.005 & 0.32 & & \\
    \hline
  \end{tabular}
\end{table*}

\end{appendix}

\end{document}